\documentclass[11pt]{article}
\usepackage{jheppub}
\usepackage{graphicx}
\usepackage{amsmath,amssymb}
\usepackage{array}
\usepackage{comment}
\usepackage{hyperref}
\usepackage{pb-diagram}
\usepackage{slashed}
\usepackage{cancel}
\usepackage{soul}
\usepackage{float}
\usepackage[normalem]{ulem}
\usepackage{tcolorbox}
\usepackage{physics}
\usepackage[compatibility=false]{caption}
\usepackage{listings} 
\usepackage[compat=1.1.0]{tikz-feynman}
\usepackage{tikz}
\usetikzlibrary{decorations.pathmorphing,decorations.markings}

\usepackage{graphicx}

\tikzset{
photon/.style={decorate, decoration={snake,amplitude=2pt, segment length=5pt}, draw=black},
particle/.style={draw=black, postaction={decorate}, decoration={markings,mark=at position .5 with {\arrow[draw=black]{>}}}},
antiparticle/.style={draw=black, postaction={decorate}, decoration={markings,mark=at position .5 with {\arrowreversed[draw=black]{>}}}},
gluon/.style={decorate, draw=black, decoration={coil,amplitude=4pt, segment length=5pt}},
goldstone/.style={draw=green,postaction={decorate},decoration={markings,mark=at position .5 with {\arrow[draw=blue]{>}}}}
}

\newcommand{\be}{\begin{equation}}
\newcommand{\ee}{\end{equation}}
\newcommand{\bea}{\begin{eqnarray}}
\newcommand{\eea}{\end{eqnarray}}

\renewcommand{\Re}{\mathrm{Re}}
\renewcommand{\Im}{\mathrm{Im}}
\newcommand{\doublet}[2]{ \left( \begin{array}{c}#1 \\ [1ex] #2 \end{array}\right) }

\def\nicefrac#1#2{\hbox{$\frac{#1}{#2}$}}

\newcommand{\Z}{\mathbb{Z}}

\newcommand{\GeV}{\mathrm{\;GeV}}

\graphicspath{{Figures/}}

\usepackage{color}
\usepackage{xcolor}
\definecolor{MyRed}{rgb}{0.9,0.1,0.1}

\definecolor{MyBlue}{rgb}{0.1,0.4,0.8}

\definecolor{MyGreen}{cmyk}{0.76,0,0.76,0.45}

\definecolor{MyBrown}{rgb}{0.396,0.263,0.129}

\definecolor{MyGrey}{cmyk}{0,0,0,0.75}

\definecolor{MyOrange}{cmyk}{0,0.5,1,0}

\definecolor{MyYellow}{cmyk}{0,0,1,0.2}

\definecolor{MyCyan}{cmyk}{1,0,0,0.2}

\definecolor{MyMagenta}{cmyk}{0,1,0,0.2}

\definecolor{Jpurple}{rgb}{255,0,255}

\newcommand{\FC}[1]{\textcolor{magenta}{F: #1}}

\begin{document} 

\title{\hfill ~ \\[-40mm]
\begin{footnotesize}
\hspace{126mm}
\normalfont{DIAS-STP-26-24}\\
\end{footnotesize}
\vspace{30mm}
\boldmath Electroweak phase transition in the presence of a two-component Dark Matter}
\author[\,a]{Francesco Costa,}
\author[\,a,b,c]{Venus Keus,}
\author[\,a]{Jasmine Thomson-Cooke}

\affiliation[a]{School of Theoretical Physics, Dublin Institute for Advanced Studies, 10 Burlington Road, Dublin, D04 C932, Ireland}
\affiliation[b]{Department of Physics and Helsinki Institute of Physics, Gustaf Hallstromin katu 2, University of Helsinki, Helsinki, FIN-00014, Finland}
\affiliation[c]{Theoretical Physics Department, CERN, 1 Esplanade des Particules, Geneva 23, CH-1211, \mbox{Switzerland}}

\emailAdd{fcosta@stp.dias.ie}
\emailAdd{venus@stp.dias.ie}
\emailAdd{jasmine@stp.dias.ie}
\abstract{
We investigate the electroweak phase transition (EWPT) in the 
$\Z_2\times\Z_2$-symmetric I(2+1)HDM, which accommodates two stable 
dark matter (DM) candidates. Using dimensional reduction and the 
two-loop effective potential, we explore one- and two-step thermal 
histories in the neutral field space of the three doublets, accounting 
for theoretical and experimental constraints. A small mass splitting 
between the two inert families favours strongly first-order phase 
transitions through their simultaneous contributions to the thermal 
potential. However, the abundance-rescaled LZ direct-detection 
constraints exclude all such transitions in our initial scans, 
while resonantly enhanced DM annihilation increases the maximum transition 
strength only to approximately $0.7$. Enhanced conversion between 
the two DM components through sizeable dark-sector quartic couplings 
can reconcile strong transitions with direct-detection constraints. 
However, the rapid renormalisation group evolution of these couplings 
compromises perturbative reliability at scales relevant to the 
finite-temperature calculation. Our results highlight the tension between the sizeable scalar interactions required to trigger a strong first-order electroweak phase transition and the stringent DM direct detection constraints.
\\

\today

}

\maketitle

\section{Introduction}\label{sec:intro}

Two of the most compelling motivations for physics beyond the 
Standard Model (SM) are of cosmological origin: the nature of dark 
matter (DM) and the origin of the baryon asymmetry of the Universe. 
Both phenomena could be intimately related to the dynamics of an 
extended scalar sector. In the SM, electroweak symmetry breaking 
in the early Universe proceeds through a smooth crossover for the 
observed Higgs boson mass, precluding the departure from thermal 
equilibrium required for conventional electroweak baryogenesis. 
Additional scalar degrees of freedom can modify the finite-temperature 
effective potential and accommodate a strongly first-order electroweak 
phase transition (EWPT), a necessary ingredient for successful 
electroweak baryogenesis. Furthermore, first-order phase transitions 
(PTs) in the early Universe can source a stochastic gravitational-wave 
(GW) background, potentially within reach of future GW observatories. 
The thermal history of an extended scalar sector therefore offers 
a complementary probe of new physics alongside collider and DM 
experiments~\cite{Bringmann:2023iuz}.

Among the simplest extensions of the SM addressing the DM problem 
is the Inert Doublet Model (IDM), hereafter referred to as the 
I(1+1)HDM, in which the SM scalar sector is supplemented by a second 
scalar doublet that is odd under an exact $\Z_2$ symmetry. The symmetry, 
preserved by the vacuum, ensures that the inert doublet neither acquires 
a vacuum expectation value~(vev) nor couples to SM fermions, rendering 
its lightest state stable. Provided that this state is electrically 
neutral, it constitutes a viable DM candidate. The phenomenology of 
the I(1+1)HDM has been extensively investigated in light of theoretical, 
collider and astrophysical 
constraints~\cite{Barbieri:2006dq,Lundstrom:2008ai,Ilnicka:2015jba,
Belyaev:2016lok}. Its additional bosonic degrees of freedom can also 
significantly modify the thermal evolution of the scalar potential, 
allowing for non-trivial patterns of electroweak symmetry 
breaking~\cite{Ginzburg:2010wa}. However, in scalar Higgs-portal 
scenarios, the interactions that favour strong transitions can 
also enhance DM scattering off nuclei, leading to a potential 
tension with the increasingly stringent limits on the 
spin-independent DM--nucleon scattering cross 
section~\cite{LZ:2024zvo}.

The assumption that the observed DM abundance is accounted for 
by a single particle species is not dictated by cosmological 
observations. Measurements by the Planck 
collaboration~\cite{Aghanim:2018eyx} constrain the total DM abundance 
without establishing its particle composition. A dark sector with 
a richer field content and non-trivial internal symmetries can 
accommodate several stable particles with distinct masses, 
interactions and relic abundances. Such multi-component DM scenarios 
introduce additional mechanisms governing thermal freeze-out and 
enrich the interplay between astrophysical, collider and cosmological 
observables~\cite{Costa:2022oaa,Costa:2022lpy,Zurek:2008qg,
Profumo:2009tb,Feldman:2010wy,Bian:2013wna,Biswas:2013nn,
Bhattacharya:2013hva,Bian:2014cja,Belanger:2014vza,Esch:2014jpa,
Arcadi:2016kmk,DuttaBanik:2016jzv,Bernal:2018aon,
Bhattacharya:2018cgx,Elahi:2019jeo,Borah:2019aeq,
Yaguna:2019cvp,Abdallah:2019svm}.

In this work, we consider a three-Higgs-doublet model (3HDM) with 
an exact $\Z_2\times\Z_2$ symmetry, containing one active and two 
inert doublets, hereafter referred to as the I(2+1)HDM. The structure 
of the scalar potential follows from the symmetry classification 
of multi-Higgs-doublet models~\cite{Ivanov:2011ae,Keus:2013hya}. 
Each inert doublet is odd under an independent $\Z_2$ symmetry, 
while the active doublet, which plays the role of the SM Higgs 
doublet, is even under both. In the phenomenologically relevant 
vacuum, only the active doublet acquires a vev, ensuring the 
stability of the lightest particle in each inert family, 
irrespective of their relative mass hierarchy. The model thus 
naturally accommodates two scalar DM candidates without introducing 
additional gauge symmetries or fermionic degrees of freedom.

The phenomenology of the $\Z_2\times\Z_2$-symmetric I(2+1)HDM 
differs substantially from that of two independent inert doublets. 
In addition to annihilation and co-annihilation processes within 
each family, the scalar potential allows for conversion processes 
between the two dark families, which can significantly modify 
their relative relic abundances. In particular, the DM component 
with the largest relic abundance need not be the one with the 
largest coupling to the Higgs boson. The zero-temperature 
phenomenology of the model was investigated in 
Ref.~\cite{Hernandez-Sanchez:2020aop}, where the complementarity 
of direct- and indirect-detection experiments in probing the two 
DM components was demonstrated. Independently of astrophysical 
searches, the two-component nature of the dark sector could also 
be probed at the Large Hadron Collider (LHC) through scalar cascade 
decays giving rise to dilepton final states accompanied by missing 
transverse energy~\cite{Hernandez-Sanchez:2022dnn}.

Here, we extend this programme of complementary probes to the 
cosmological history of the model, investigating whether the 
additional scalars responsible for the two-component nature of 
DM can also facilitate a strongly first-order EWPT while remaining 
consistent with experimental constraints. Two features of the 
I(2+1)HDM are particularly relevant to this question.

First, since direct-detection rates are weighted by the relic 
fraction of each DM component, efficient conversion processes 
can suppress the direct-detection signal of one species without 
requiring a corresponding suppression of its Higgs-portal 
interaction. This opens up the possibility of an approximate 
separation between the phenomenological roles of the two inert 
doublets: one accounting for most of the surviving inert-sector 
DM abundance, while the other contributes more significantly 
to the dynamics of electroweak symmetry breaking.

Second, the presence of two inert doublets substantially enriches 
the vacuum structure of the scalar potential. Although the 
present-day vacuum must preserve the $\Z_2\times\Z_2$ symmetry 
to ensure the stability of both DM candidates, intermediate 
phases in which one or both inert doublets acquire non-zero 
vevs can be realised at finite temperature, giving rise to 
multi-step thermal histories. Quartic interactions entirely 
within the dark sector, some of which do not directly enter 
the leading-order DM annihilation or scattering processes, can 
then play an important role in determining the relative depths 
of the competing minima and the sequence of symmetry breaking.

Extended inert scalar sectors with suitable symmetry assignments 
can also accommodate sources of CP violation confined to the dark 
sector~\cite{Cordero-Cid:2016krd,Keus:2016orl,Cordero:2017owj,
Cordero-Cid:2018man,Cordero-Cid:2020yba}. In the present analysis, 
we consider a CP-conserving scalar potential and restrict the 
thermal evolution to CP- and charge-conserving background field 
configurations. Our objective is to establish whether a strongly 
first-order EWPT can be accommodated in the presence of a 
two-component DM sector, rather than to provide a complete 
mechanism for electroweak baryogenesis.

To this end, we investigate representative benchmark scenarios 
characterised by different mass hierarchies within and between 
the two inert families. We impose theoretical constraints from 
boundedness from below, global vacuum stability and perturbative 
unitarity, together with experimental constraints from electroweak 
precision observables, Higgs measurements, collider searches and 
DM experiments. In particular, requiring the phenomenologically 
relevant electroweak vacuum to be the global minimum of the 
zero-temperature scalar potential introduces correlations between 
the inert self-couplings and the Higgs-portal couplings, which 
we retain throughout our numerical scans.

We employ the framework of dimensional reduction, evaluating 
the effective potential of the resulting three-dimensional 
effective field theory (EFT) at two-loop order. The inclusion 
of higher-order corrections is important for a quantitatively 
reliable determination of the properties of the 
EWPT~\cite{Laine:2017hdk,Niemi:2024vzw}. We follow the thermal 
evolution in the real neutral field space of all three doublets, 
allowing for both one-step and multi-step thermal histories.

Our results show that a small mass splitting between the two 
inert families favours strong transitions by allowing both 
doublets to contribute appreciably to the finite-temperature 
effective potential. However, the direct-detection constraints 
exclude all strongly first-order transitions in our initial 
scans. We investigate two mechanisms for alleviating this tension: 
resonantly enhanced annihilation near the Higgs pole and enhanced 
conversion between the two DM components. While the former 
increases the transition strength, it does not yield strongly 
first-order transitions within the parameter region investigated. 
The latter opens regions in which the perturbative calculation 
predicts strongly first-order transitions compatible with 
direct-detection constraints. However, the sizeable dark-sector 
quartic couplings required in these regions exhibit rapid 
renormalisation group (RG) evolution, compromising the reliability 
of the perturbative description at scales relevant to the 
finite-temperature calculation. Our results highlight the importance 
of assessing DM phenomenology, finite-temperature dynamics and 
perturbative consistency within a unified framework.

The remainder of this paper is organised as follows. In 
Section~\ref{sec:model}, we introduce the 
$\Z_2\times\Z_2$-symmetric I(2+1)HDM, its scalar mass spectrum 
and physical parameter basis. In Section~\ref{sec:constraints}, 
we discuss the theoretical and experimental constraints. 
Section~\ref{sec:DM} reviews the two-component DM phenomenology, 
with particular emphasis on conversion processes, and introduces 
the benchmark scenarios. In Section~\ref{sec:PT}, we investigate 
the EWPT, discussing the qualitative expectations from the 
one-loop effective potential and presenting our two-loop 
numerical results. In Section~\ref{sec:DD_PT}, we explore the 
interplay between direct-detection constraints and the viability 
of strong transitions, investigating the role of resonant 
annihilation and enhanced conversion. Our conclusions and outlook 
are presented in Section~\ref{sec:conclusion}. The dependence 
of the PT dynamics on the dark-sector quartic couplings is 
discussed in Appendix~\ref{sec:DarkCouplings}.

\section{The model}
\label{sec:model}

The most general $\Z_2\times \Z_2$ symmetric 3HDM potential has the following form \cite{Ivanov:2011ae,Keus:2013hya}  
\bea
\label{eq:potential}
V &=& V_0+V_{\Z_2 \times \Z_2}\,,\\[1mm]
V_0 &=& - \mu^2_{1} (\phi_1^\dagger \phi_1) -\mu^2_2 (\phi_2^\dagger \phi_2) - \mu^2_3(\phi_3^\dagger \phi_3) \nonumber
+ \lambda_{11} (\phi_1^\dagger \phi_1)^2+ \lambda_{22} (\phi_2^\dagger \phi_2)^2  + \lambda_{33} (\phi_3^\dagger \phi_3)^2 \nonumber\\
&& + \lambda_{12}  (\phi_1^\dagger \phi_1)(\phi_2^\dagger \phi_2)
+ \lambda_{23}  (\phi_2^\dagger \phi_2)(\phi_3^\dagger \phi_3) + \lambda_{31} (\phi_3^\dagger \phi_3)(\phi_1^\dagger \phi_1) \nonumber\\
&& + \lambda'_{12} (\phi_1^\dagger \phi_2)(\phi_2^\dagger \phi_1) 
+ \lambda'_{23} (\phi_2^\dagger \phi_3)(\phi_3^\dagger \phi_2) + \lambda'_{31} (\phi_3^\dagger \phi_1)(\phi_1^\dagger \phi_3),  \nonumber\\[1mm]
V_{\Z_2 \times \Z_2}&=&  \lambda_1 (\phi_1^\dagger \phi_2)^2 + \lambda_2(\phi_2^\dagger \phi_3)^2 + \lambda_3 (\phi_3^\dagger \phi_1)^2 + \mathrm{h.c.}\,, \nonumber 
\eea
where $V_0$ is invariant under any phase rotation, while $V_{\Z_2 \times \Z_2}$ ensures symmetry under the $\Z_2 \times \Z_2$ group generated by
\be 
g_{\Z_2} = \mathrm{diag}(-1,1,1)\, , \qquad
g_{\Z'_2} = \mathrm{diag}(1,-1,1) \,.
\ee
With this charge assignment, the only doublet odd under the $\Z_2$ symmetry is $\phi_1$, the only doublet odd under the $\Z'_2$ symmetry is $\phi_2$, and $\phi_3$ is even under both $\Z_2$ and $\Z'_2$.
We take all parameters of the potential to be real, so that there is no explicit CP violation in the scalar sector; in particular, we do not consider dark CP violation~\cite{Cordero-Cid:2016krd,Keus:2016orl,Cordero:2017owj,Cordero-Cid:2018man,Cordero-Cid:2020yba}. 

We extend the $\Z_2 \times \Z_2$ to the full Lagrangian by assigning an even $\Z_2 \times \Z_2$ charge to all SM gauge bosons and fermions. 
Following this choice, the Yukawa interactions are set to ``Type-I'' interactions, i.e., only the third doublet, $\phi_3$, will couple to fermions:
\bea
\mathcal{L}_{Y} = \Gamma^u_{mn} \bar{q}_{m,L} \tilde{\phi}_3 u_{n,R} + \Gamma^d_{mn} \bar{q}_{m,L} \phi_3 d_{n,R}
+  \Gamma^e_{mn} \bar{l}_{m,L} \phi_3 e_{n,R} + \mathrm{h.c.}\,,  \label{eq:yukawa}
\eea
Since only $\phi_3$ couples to fermions, there are no tree-level flavour-changing neutral currents (FCNCs). Moreover, as the zero-temperature vacuum respects the $\Z_2\times\Z_2$ symmetry, the inert scalars do not couple to fermions at all.

\subsection{The mass spectrum}
\label{sec:00vvac}

The composition of the doublets in the vacuum configuration respecting the $\Z_2 \times \Z_2$ symmetry of the potential has the following form:
\be 
\phi_1= \doublet{$\begin{scriptsize}$ H^+_1 $\end{scriptsize}$}{\frac{H_1+iA_1}{\sqrt{2}}} ,\quad 
\phi_2= \doublet{$\begin{scriptsize}$ H^+_2 $\end{scriptsize}$}{\frac{H_2+iA_2}{\sqrt{2}}} , \quad 
\phi_3= \doublet{$\begin{scriptsize}$ G^+ $\end{scriptsize}$}{\frac{v+h+iG^0}{\sqrt{2}}} \, ,
\label{eq:vac-00v}
\ee
and the extremum condition for this state reads:
\be 
v^2=\frac{\mu_3^2}{\lambda_{33}}\,.
\label{eq:00vex}
\ee
In this vacuum configuration, which will be referred to as the \texttt{\,00v\,} vacuum state, the doublet even under the $\Z_2 \times \Z_2$ symmetry, $\phi_3$, is the only one that develops a vacuum expectation value~(vev) and is referred to as the \textit{active} doublet. This doublet plays the role of the SM Higgs doublet in which $h$ is the SM-like Higgs boson and $G^0$ and $G^\pm$ are the would-be Goldstone bosons. Note that the tree-level interactions of $h$ are identical to those of the SM-Higgs boson, and its mass is fixed through the tadpole conditions to be:
\be
m^2_h= 2\mu_3^2 = 2 v^2 \lambda_{33}\,.
\ee

The doublets odd under the $\Z_2 \times \Z_2$ symmetry, $\phi_1$ and $\phi_2$, which do not acquire a vev are referred to as \textit{inert} or \textit{dark} doublets. The lightest neutral particle from each doublet is a DM candidate stabilised by their respective $\Z_2$ symmetries.
Each doublet consists of two neutral particles\footnote{As usual, inert scalars $H_i$ and $A_i$ have opposite CP parity, as evident from the gauge interactions, however it is not possible to establish their definite CP properties, as they do not couple to fermions.}, $H_i$ and $A_i$, and two charged $H^\pm_i$, $i=1,2$. The mass spectrum is as follows:
\bea
&& m^2_{H_1}= -\mu^2_1  +\frac{1}{2}(\lambda_{31}+\lambda'_{31} +2\lambda_3 )v^2 \equiv -\mu_1^2 + \Lambda_3 v^2 \,, \label{eq:massmh1}\\
&& m^2_{A_1}= -\mu^2_1  +\frac{1}{2}(\lambda_{31}+\lambda'_{31} -2\lambda_3)v^2 \equiv -\mu_1^2 + \bar{\Lambda}_3 v^2\,,\\
&& m^2_{H^\pm_1}= -\mu^2_1 +\frac{1}{2}\lambda_{31}v^2\,, 
\\
&& m^2_{H_2}= -\mu^2_2  +\frac{1}{2}(\lambda_{23}+\lambda'_{23} +2\lambda_2)v^2\equiv -\mu_2^2 + \Lambda_2 v^2\,, \label{eq:massmh2}\\
&& m^2_{A_2}= -\mu^2_2  +\frac{1}{2}(\lambda_{23}+\lambda'_{23} -2\lambda_2)v^2\equiv -\mu_2^2 + \bar{\Lambda}_2 v^2\,,\\
&& m^2_{H^\pm_2}= -\mu^2_2 +\frac{1}{2}\lambda_{23} v^2\,. \label{eq:massmhc2}
\eea
In principle any particle among $(H_i, A_i, H^\pm_i)$ in each family can be the lightest. We dismiss the possibility of $H^\pm_i$ being the lightest, and without loss of generality, take $H_i$ to be the lightest particle in each family and hence the DM candidate.\footnote{Choosing between $H_1$ and $A_1$ (or $H_2$ and $A_2$) is related only to a change of the sign of the quartic parameter $\lambda_{3}$ ($\lambda_2$) and has no impact on the phenomenology.} Requiring that $m_{H_i} < m_{A_i}, m_{H^\pm_i}$ we obtain the following relations between parameters:
\be
\lambda_2<0, \;\; \lambda_3<0, \;\; \lambda_{31}'+ 2\lambda_3<0, \;\; \lambda_{23}'+ 2\lambda_2<0\,. \label{eq:Hlightest}
\ee
Note that, unlike in  many $\Z_n$ symmetric models, the two lightest states from two doublets are automatically stable, regardless of their mass relation, as they are stabilised by different $\Z_2$ symmetries.

\subsection{Physical parameters}
\label{sec:parameters}

The parameters of the potential can be rewritten in terms of physical observables, such as masses and couplings. For our study, we choose the following masses and couplings as the physical parameter basis:
\be
v,\, m_h,\, m_{H_1}, \,m_{H_2},\, m_{A_1},\, m_{A_2},\, m_{H^\pm_1},\, m_{H^\pm_2},\, \Lambda_2,\, \Lambda_3,\, \Lambda_1,\, \lambda_{11},\, \lambda_{22},\, \lambda_{12}, \,\lambda'_{12} \,,\label{eq:physpar}
\ee
where the $\Lambda_i$ couplings are 
\be 
g_{hH_1H_1} \equiv 2 \Lambda_3 \,, \qquad g_{hH_2H_2} \equiv 2 \Lambda_2 \,,
\qquad g_{H_1H_1H_2H_2} \equiv 2 \Lambda_1  \,,
\ee
as they appear in the interaction terms in the Lagrangian
\be 
-\mathcal{L} \, \supset \, \nicefrac{v}{2}\, g_{hH_1H_1}\, h H_1 H_1 
\,+\, \nicefrac{v}{2} \,g_{hH_2H_2} \,h H_2 H_2 
\,+ \, \nicefrac{1}{4} \, g_{H_1H_1H_2H_2} \,H_1 H_1 H_2 H_2 \,.
\ee
The self-couplings $\lambda_{11},\, \lambda_{22},\, \lambda_{12},\, \lambda'_{12}$ correspond exactly to the terms in Eq.~\eqref{eq:potential}, while the remaining parameters are related to our chosen physical basis as follows:
\bea
&& \mu_1^2=-m_{H_1}^2+\Lambda_{3}v^2 \,, \\[0.5mm]
&& \lambda_{3}=(m_{H_1}^2-m_{A_1}^2)/(2v^2)\,, \\[0.5mm]
&& \lambda_{31}'=(m_{H_1}^2+m_{A_1}^2-2m_{H^\pm_1}^2)/v^2\,, \\[0.5mm]
&& \lambda_{31}=2\Lambda_{3}-2\lambda_{3}-\lambda_{31}'\,, \\[0.5mm]
&& \mu_2^2=-m_{H_2}^2+\Lambda_{2}v^2\,, \\[0.5mm]
&& \lambda_{2}=(m_{H_2}^2-m_{A_2}^2)/(2v^2)\,,\\[0.5mm]
&& \lambda_{23}'=(m_{H_2}^2+m_{A_2}^2-2m_{H^\pm_2}^2)/v^2\,, \\[0.5mm]
&& \lambda_{23}=2\Lambda_{2}-2\lambda_{2}-\lambda_{23}'\,,\\[0.5mm]
&& \lambda_1 = \Lambda_1 - (\lambda_{12}+\lambda'_{12})/2\,.
\eea

\section{Theoretical and experimental constraints}
\label{sec:constraints}

The parameter space of the I(2+1)HDM is subject to several theoretical and phenomenological requirements. We impose the following conditions to ensure that the electroweak vacuum is stable, and restrict the scalar couplings to the perturbative regime. We further account for constraints from electroweak precision observables, collider searches, Higgs measurements, and Dark Matter experiments. A detailed discussion of the full zero-temperature phenomenology of the model can be found in Ref.~\cite{Hernandez-Sanchez:2020aop}.

\paragraph{Stability of the potential:}
At zero temperature, we require the scalar potential to be bounded from below. These conditions are imposed in the parameter selection used for the numerical analysis. We adopt the following sufficient bounded-from-below conditions~\cite{Grzadkowski:2009bt}:
\bea
&& \lambda_{ii}>0, \quad i =1,2,3, \label{eq:positivity1} \\[1mm]
&& \lambda_x > - 2 \sqrt{\lambda_{11} \lambda_{22}}, \quad
\lambda_y > - 2 \sqrt{\lambda_{11} \lambda_{33}}, \quad
\lambda_z > - 2 \sqrt{\lambda_{22} \lambda_{33}}, \label{eq:positivity2}\\[1.5mm]
&&\left\lbrace  \begin{array}{l} 
\sqrt{\lambda_{33}} \lambda_x + \sqrt{\lambda_{11}} \lambda_z
+\sqrt{\lambda_{22}} \lambda_y \geq 0\\[1mm]
\quad \textrm{or}\\[1mm]
\lambda_{33} \lambda_x^2 + \lambda_{11} \lambda_z^2+\lambda_{22} \lambda_y^2
-\lambda_{11} \lambda_{22} \lambda_{33}
-2 \lambda_x \lambda_y \lambda_z <0 ,
\end{array}\right.
\label{eq:positivity3}
\eea
where
\bea
\lambda_x &=& \lambda_{12}+\textrm{min}(0,\lambda_{12}'-2|\lambda_1|),\\
\lambda_y &=& \lambda_{31}+\textrm{min}(0,\lambda_{31}'-2|\lambda_3|),\\
\lambda_z &=& \lambda_{23}+\textrm{min}(0,\lambda_{23}'-2|\lambda_2|).
\eea
These conditions are sufficient, but not necessary: bounded-from-below regions that do not satisfy them can exist~\cite{Faro:2019vcd}. We conservatively do not include such regions.

\paragraph{Stability of the vacuum:}
In addition to the bounded-from-below conditions discussed above, we require the electroweak vacuum \texttt{\,00v\,} to be the global minimum of the zero-temperature potential. For \texttt{\,00v\,} to be a local minimum, all physical scalar squared masses must be positive. With the mass ordering of Eq.~\eqref{eq:Hlightest}, this requires the simultaneous realisation of
\be 
v^2=\frac{\mu_3^2}{\lambda_{33}} > 0 \qquad \mbox{and} \qquad 
\Lambda_2 > \frac{\mu^2_2}{v^2} \qquad \mbox{and} \qquad 
\Lambda_3 > \frac{\mu^2_1}{v^2}\,.
\label{eq:00v-loc}
\ee
We further require its potential energy to be lower than that of every coexisting extremum \texttt{X},
\be
\mathcal{V}_{\texttt{\,00v\,}}
= -\frac{\mu_3^4}{4\lambda_{33}}
< \mathcal{V}_{\texttt{X}}.
\label{eq:00v-glob}
\ee 
The complete classification of the stationary points and the corresponding vacuum-depth conditions in the $\mathbb{Z}_2\times\mathbb{Z}_2$-symmetric I(2+1)HDM were derived in Ref.~\cite{Hernandez-Sanchez:2020aop}. We impose these conditions numerically and do not consider parameter points for which \texttt{\,00v\,} is only metastable.

A phenomenologically relevant consequence follows from combining these requirements with the boundedness-from-below conditions. In the physical basis, the Higgs-portal couplings are restricted to
\be 
-\sqrt{\lambda_{33}\lambda_{22}} < \Lambda_2
< \sqrt{\lambda_{33}\lambda_{22}}+\frac{m_{H_2}^2}{v^2},
\qquad
-\sqrt{\lambda_{33}\lambda_{11}} < \Lambda_3
< \sqrt{\lambda_{33}\lambda_{11}}+\frac{m_{H_1}^2}{v^2}.
\label{eq:Lam23stab}
\ee 
The upper bounds follow from requiring \texttt{\,00v\,} to lie below the \texttt{\,0v0\,} and \texttt{\,v00\,} extrema, while the lower bounds coincide with Eq.~\eqref{eq:positivity2}, since $\lambda_z=2\Lambda_2$ and $\lambda_y=2\Lambda_3$ for the mass ordering of Eq.~\eqref{eq:Hlightest}.
Thus, although $\lambda_{11}$ and $\lambda_{22}$ do not enter the tree-level collider and DM phenomenology directly, they constrain the viable Higgs-portal couplings $\Lambda_2$ and $\Lambda_3$. This interplay between the dark-sector self-couplings, the vacuum structure, and the portal interactions is retained throughout our parameter scans.

\paragraph{Perturbative unitarity:}
Perturbative unitarity of scalar $2\to2$ scattering requires the absolute values of all scattering-matrix eigenvalues to be below $8\pi$. The complete set of eigenvalue conditions in the I(2+1)HDM was derived in Refs.~\cite{Moretti:2015cwa,Hernandez-Sanchez:2020aop} and applied to the present model. Although the precise bounds on individual quartic couplings depend on the full set of parameters, the following estimates are useful in cases where the remaining quartics are small:
\be 
\lambda_{11},\,\lambda_{22}\lesssim \frac{4\pi}{3},\qquad
-0.735\lesssim \Lambda_{2,3}\lesssim 2\pi,\qquad
-\frac{4\pi}{3}\lesssim \Lambda_1\lesssim 2\pi .
\ee 
Here, the lower estimate for $\Lambda_{2,3}$ combines the unitarity bound on the inert self-couplings with the vacuum-stability condition in Eq.~\eqref{eq:Lam23stab}, whereas their upper estimate follows directly from perturbative unitarity. These values provide a useful reference for the perturbative parameter region considered below.

\paragraph{Electroweak precision observables:}
We require a $2\sigma$ agreement with the electroweak precision observables, which are parametrised through the electroweak oblique parameters, $S, T, U$~\cite{ParticleDataGroup:2026mpi,Hernandez-Sanchez:2020aop}. 
Unlike in the I(1+1)HDM, the contributions from the two inert doublets can partially cancel. Consequently, sizeable splittings within one doublet can be compatible with electroweak precision data when compensated by the contribution of the second doublet. In particular, the relative ordering of the heavier neutral and charged states is controlled by
\be
m_{A_1}^2-m_{H_1^\pm}^2
= \frac{v^2}{2}\left(\lambda_{31}'-2\lambda_3\right) \,,
\qquad
m_{A_2}^2-m_{H_2^\pm}^2
= \frac{v^2}{2}\left(\lambda_{23}'-2\lambda_2\right)\,.
\label{eq:charged-neutral-splittings}
\ee
The two inert doublets can therefore realise different mass orderings. Although electroweak precision data permit flipped hierarchies, we focus on $m_{H_i}<m_{A_i}<m_{H_i^\pm}$ ($i=1,2$) ordering in our analysis.

\paragraph{Collider searches for new physics:}
To avoid non-standard decays of the electroweak gauge bosons, which would modify their measured widths, we impose
\be 
\label{eq:gwgz}
m_{H_i}+m_{H^\pm_i}\geq m_W \,,\qquad
m_{A_i}+m_{H^\pm_i}\geq m_W\,,\qquad
m_{H_i}+m_{A_i}\geq m_Z\,,\qquad
(i=1,2)
\ee
for any possible pair of inert scalars. We further apply the LEP\,II exclusion obtained for the I(1+1)HDM~\cite{Lundstrom:2008ai} which excludes parameter points that satisfy simultaneously 
\be 
\label{eq:leprec}
m_{A_i}\leq 100\,\GeV \qquad \mbox{and} \qquad 
m_{H_i}\leq 80\,\GeV\qquad \mbox{and} \qquad 
m_{A_i}-m_{H_i}\geq 8\,\GeV \,.
\ee
Such mass relations would give rise to visible dilepton or dijet signatures accompanied by missing energy.

\paragraph{Charged scalar mass and lifetime:} 
We impose the conservative, model-independent lower bound
$m_{H^\pm_i}>70\,\GeV$ for the charged-scalar masses ($i=1,2$)~\cite{Pierce:2007ut}. Moreover, we do not consider scenarios containing potentially long-lived charged particles and, following Ref.~\cite{Heisig:2018kfq}, require the charged-scalar lifetime to satisfy $\tau\leq10^{-7}\,{\rm s}$.

\paragraph{Higgs mass and signal strengths:}
The combined ATLAS and CMS measurement of the Higgs boson 
mass yields~\cite{ATLAS:2016neq}
\be
m_h = 125.09 \pm 0.21 \textrm{ (stat.)} 
 \pm 0.11 \textrm{ (syst.)} \; \GeV.
\ee
The measured properties of the Higgs boson discovered at the LHC 
are consistent with the SM predictions. By construction, the 
scalar $h$ is SM-like, with tree-level couplings to 
massive gauge bosons and fermions identical to that of the SM-Higgs. Its loop-induced coupling to gluons also remains 
unchanged at leading order. Nevertheless, the presence of 
additional inert scalars can modify several Higgs observables, 
providing important constraints on the parameter space of the 
model.

The total decay width of the Higgs boson can receive 
contributions from decays into pairs of inert scalars, 
$h \to S_iS_i$ with $S_i=H_i, A_i, H^\pm_i$ $(i=1,2)$, whenever kinematically accessible, \textit{i.e.}, for 
$m_{S_i} < m_h/2$. We impose the CMS upper limit on the invisible 
Higgs branching ratio, $\textrm{BR}(h \to \textrm{inv.}) < 0.107$~\cite{CMS:2023sdw}, 
together with the upper bound on the total Higgs decay width, 
$\Gamma_{\rm tot} \leq 4.1 \; \textrm{MeV}$~\cite{Cepeda:2019klc}.

The charged inert scalars also modify loop-induced decays 
already present in the SM, most notably $h \to \gamma\gamma$: 
the partial width $\Gamma(h\to\gamma\gamma)$ receives 
additional contributions from the two charged inert scalars. 
These contributions enter at the same perturbative order as 
the leading SM amplitude and can interfere constructively or 
destructively with it, depending on the corresponding 
Higgs-charged-scalar couplings. Consequently, measurements of 
the Higgs diphoton signal strength provide complementary 
constraints on the masses and Higgs couplings of the charged 
inert scalars. We require the corresponding signal strength to agree within $2\sigma$ with the combined ATLAS and CMS Run 2 result $\mu_{\gamma\gamma}=1.10\pm0.06$~\cite{ParticleDataGroup:2026mpi}.

\paragraph{DM constraints:}
The two DM candidates, $H_1$ and $H_2$ need not account for the full observed DM abundance. We therefore require only that their combined relic density is below the observed value,
\be 
\label{eq:planck-relic}
\Omega_{\rm tot}h^2 = \Omega_{{H_1}}h^2 + \Omega_{{H_2}}h^2
\leq \Omega_{\rm obs}h^2 ,
\ee
where the Planck measurement is~\cite{Aghanim:2018eyx}
\be
\Omega_{\rm obs}h^2 = 0.1200 \pm 0.0012.
\label{eq:PLANCK_lim}
\ee
Thus, points with $\Omega_{\rm tot} h^2 \leq\Omega_{\rm obs}h^2$ are allowed, while those predicting a larger abundance are excluded. The spin-independent DM--nucleon scattering cross section is constrained by direct-detection searches, for which we use the most recent LZ bound~\cite{LZ:2024zvo}. 
For each DM component $H_i$, the predicted 
direct-detection rate is rescaled by its fraction 
of the total observed DM abundance,
\begin{align}
\xi_i=\frac{\Omega_{H_i}}{\Omega_{\rm tot}},
\label{eq:DD_fractions}
\end{align}
assuming that the local DM density fractions 
follow their cosmological counterparts. The 
corresponding annihilation signals relevant to 
indirect-detection searches are rescaled by 
$\xi_i^2$ for annihilation processes involving 
two identical DM particles.
For a light DM particle annihilating into $b\bar b$ or $\tau^+\tau^-$, Fermi-LAT data exclude the canonical thermal cross section, $\langle\sigma v\rangle\simeq3\times10^{-26}\,{\rm cm}^3/{\rm s}$, for $m_{\rm DM}\lesssim100\,\GeV$~\cite{Ackermann:2015zua}. At larger masses, PAMELA and Fermi-LAT constrain cross sections of order $\langle\sigma v\rangle\simeq10^{-25}\,{\rm cm}^3/{\rm s}$ for $m_{\rm DM}\simeq200\,\GeV$ in the $b\bar b$, $\tau^+\tau^-$, and $W^+W^-$ channels~\cite{Cirelli:2013hv}.


\section{DM in the \texorpdfstring{$\Z_2 \times \Z_2$}{Z2 × Z2}-symmetric I(2+1)HDM}
\label{sec:DM}
The exact $\Z_2\times\Z_2$ symmetry renders the lightest state in each inert family stable. We choose the CP-even scalars $H_1$ and $H_2$ as the two DM candidates. Their phenomenology, including the relic-density calculation and experimental constraints, was studied in detail in Ref.~\cite{Hernandez-Sanchez:2020aop}. In the present work, we use \texttt{micrOMEGAs}~7.1.1~\cite{Belanger:2026asz} to study representative benchmark scenarios.

\begin{figure}[t!]
\begin{center}
\begin{tikzpicture}[thick,scale=0.75]
\draw[dashed] (0,1.1) -- (1.2,0);
\draw[dashed] (0,-1.1) -- (1.2,0);
\draw[dashed] (1.2,0) -- (3.0,0) ;
\draw[dashed] (3.0,0) -- (4.2,1.1);
\draw[dashed] (3.0,0) -- (4.2,-1.1);
\draw (0,1.1) node[black,above] {$H_2$};
\draw (0,-1.1) node[black,below] {$H_2$};
\draw (2.1,0) node[black,above,yshift=0.05cm] {$h$};
\draw (4.2,1.1) node[black,above] {$H_1$};
\draw (4.2,-1.1) node[black,below] {$H_1$};
\draw (0,0) node[black,above,xshift=1.8cm,yshift=-1.8cm] {(a)};
\end{tikzpicture}
\hspace{8mm}
\begin{tikzpicture}[thick,scale=0.75]
\draw[dashed] (0,1.1) -- (2.1,0);
\draw[dashed] (0,-1.1) -- (2.1,0);
\draw[dashed] (2.1,0) -- (4.2,1.1);
\draw[dashed] (2.1,0) -- (4.2,-1.1);
\draw (0,1.1) node[black,above] {$H_2$};
\draw (0,-1.1) node[black,below] {$H_2$};
\draw (4.2,1.1) node[black,above] {$H_1$};
\draw (4.2,-1.1) node[black,below] {$H_1$};
\draw (0,0) node[black,above,xshift=1.8cm,yshift=-1.8cm] {(b)};
\end{tikzpicture}
\hspace{8mm}
\begin{tikzpicture}[thick,scale=0.75]
\draw[dashed] (0,1.1) -- (1.2,0);
\draw[dashed] (0,-1.1) -- (1.2,0);
\draw[photon] (1.2,0) -- (3.0,0);
\draw[dashed] (3.0,0) -- (4.2,1.1);
\draw[dashed] (3.0,0) -- (4.2,-1.1);
\draw (0,1.1) node[black,above] {$H_2$};
\draw (0,-1.1) node[black,below] {$A_2$};
\draw (2.1,0) node[black,above,yshift=0.05cm] {$Z$};
\draw (4.2,1.1) node[black,above] {$A_1$};
\draw (4.2,-1.1) node[black,below] {$H_1$};
\draw (0,0) node[black,above,xshift=1.8cm,yshift=-1.8cm] {(c)};
\end{tikzpicture}\\[-3mm]
\caption{\small DM conversion processes through (a) Higgs-mediated conversion, (b) contact-interaction conversion and (c) $Z$-mediated conversion through coannihilation channels. }
\label{fig:conversion}
\end{center}
\end{figure}
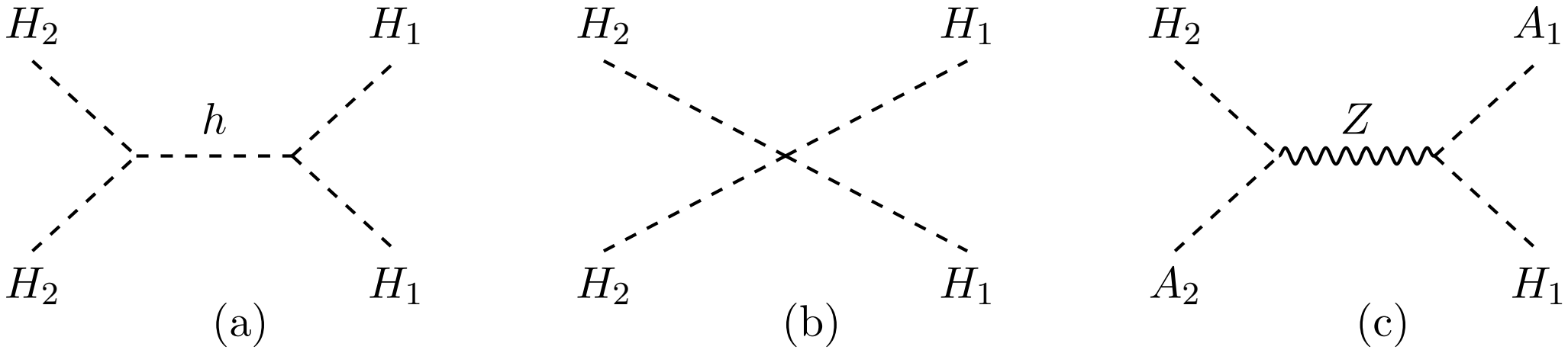

Besides the usual annihilation and co-annihilation processes within each dark family,
\begin{equation}
S_i S_i \to {\rm SM\,SM} \qquad \mbox{where}\qquad  S_i=H_i, A_i, H^\pm_i \quad (i=1,2)\,,
\end{equation}
the model admits conversion processes between the two dark sectors, 
\begin{equation}
S_2 S_2 \to S_1 S_1.
\end{equation}
Here, $S_1$ and $S_2$ denote particles belonging to the first and second dark families, respectively. While the exact discrete symmetry forbids semi-annihilation processes, it does not forbid such pair conversions. These processes can substantially affect the relative abundances of the two stable particles and distinguish the model from two completely decoupled inert doublets. Representative conversion processes are shown in Fig.~\ref{fig:conversion}.

Higgs-mediated conversion, such as $H_2H_2\to h^\ast\to H_1H_1$, is controlled by the product of the Higgs-portal couplings $\Lambda_2$ and $\Lambda_3$. Conversion via the contact interaction is governed by the dark quartic coupling $\Lambda_1$, while gauge-mediated processes, such as $H_2A_2\to Z^\ast\to H_1A_1$, can be important when the corresponding states are sufficiently close in mass. The relative importance of these processes depends on the mass spectrum and on the scalar couplings. 

The couplings of the DM particles to the Higgs boson, $\Lambda_2$ and $\Lambda_3$, govern not only DM annihilation and Higgs-mediated conversion processes, but also possible invisible Higgs decays and the direct- and indirect-detection phenomenology. The vertices most relevant for these processes are
\bea
g_{hH_1H_1} &=& 2\lambda_3+\lambda_{31}+\lambda_{31}'
=2\Lambda_3\,,
\\
g_{hH_2H_2} &=& 2\lambda_2+\lambda_{23}+\lambda_{23}'
=2\Lambda_2\,,
\\
g_{hA_1A_1} &=& -2\lambda_3+\lambda_{31}+\lambda_{31}'
=2\Lambda_3+2\frac{m^2_{A_1}-m^2_{H_1}}{v^2}\,,
\label{Eq:cubic-couplings}
\\
g_{hA_2A_2} &=& -2\lambda_2+\lambda_{23}+\lambda_{23}'
=2\Lambda_2+2\frac{m^2_{A_2}-m^2_{H_2}}{v^2}\,.
\eea

The dark self-coupling parameters, $\lambda_1$, $\lambda_{12}$, and $\lambda_{12}'$ govern interactions between the two dark families and can affect the relic abundances through conversion processes. In particular,
\bea
g_{H_1H_1H_2H_2} &=&
2\lambda_1+\lambda_{12}+\lambda_{12}'
=2\Lambda_1\,,
\\
g_{A_1A_1H_2H_2}
=g_{A_2A_2H_1H_1} &=&
-2\lambda_1+\lambda_{12}+\lambda_{12}'
=-2\Lambda_1+2(\lambda_{12}+\lambda_{12}')\,.
\eea
By contrast, $\lambda_{11}$ and $\lambda_{22}$ do not enter the leading tree-level DM processes directly. They nevertheless constrain the viable parameter space through the zero-temperature vacuum conditions discussed in Section~\ref{sec:constraints}.

\subsection{Benchmark scenarios relevant for DM}

We parametrise the inert mass spectrum in terms of the splitting between the two CP-even states and the neutral and charged splittings within each set:
\be
\Delta = m_{H_2} - m_{H_1},\quad
\delta_{a_i} = m_{A_i} - m_{H_i},\quad  \delta_{c_i} = m_{H^\pm_i} - m_{H_i}, \qquad i=1,2.
\label{eq:def-of-deltas}
\ee
To systematically explore the parameter space of the model, we define the following benchmark scenarios, each designed to capture the characteristic phenomenological behaviour of a distinct region of the parameter space.
\begin{itemize}
\item 
\textbf{Scenario A} with large $\Delta, \delta_{a_i}, \delta_{c_i}$: 
\be 
m_{H_1} \ll  m_{A_1}, m_{H^\pm_1} \qquad \mbox{and} \qquad  m_{H_2} \ll  m_{A_2}, m_{H^\pm_2}
\ee 
The DM candidate in each family is significantly lighter than the other inert particles of the same family.
There are no coannihilation channels, and the DM candidates primarily annihilate through 
\be 
H_1H_1 \to h  \to f \bar{f}\,, \quad
H_1H_1 \to h  \to V^{(*)} V^{(*)}\, , \quad 
H_1H_1 \to V^{(*)} V^{(*)}\,,
\ee 
with virtual gauge-boson final states contributing below the corresponding on-shell thresholds. This case resembles the standard Higgs-portal and I(1+1)HDM frameworks.

In this scenario, the large mass splitting between the two DM particles (and the two dark families) enhances the efficiency of the conversion processes:
\be 
H_2 H_2 \to h \to H_1 H_1, \quad
A_2 A_2 \to h \to H_1 H_1, \quad
H^\pm_2 H^\pm_2 \to h \to H_1 H_1,
\ee 
with the following four-point interactions being dominant for larger $H_1$ masses
\be 
H_2 H_2 \to H_1 H_1, \quad
A_2 A_2 \to H_1 H_1, \quad
H^\pm_2 H^\pm_2  \to H_1 H_1\,. 
\ee

\item 
\textbf{Scenario B} with small $\Delta$ and large $\delta_{a_i}, \delta_{c_i}$:
\be 
m_{H_1} \approx m_{H_2} \ll m_{A_{1}}, m_{A_{2}}, m_{H^\pm_{1}}, m_{H^\pm_{2}}
\ee
The two DM states, $H_1$ and $H_2$, are close in mass, while all other inert particles are decoupled. Within each family, the annihilation processes are the same as in scenario A. 
While coannihilation with the CP-odd and charged states is suppressed by large mass splittings, the small mass difference between $H_2$ and $H_1$ reduces the kinematic efficiency of the $H_2H_2 \to H_1 H_1$ conversion process: conversion can nevertheless become efficient for sizeable $\Lambda_1$, which we exploit in Section~\ref{sec:DD_conversion}.

\item 
\textbf{Scenario C} with large $\Delta, \delta_{c_i}$ and small $\delta_{a_i}$: 
\be 
m_{H_1} \approx  m_{A_1} \ll m_{H^\pm_1} \qquad \mbox{and} \qquad m_{H_2} \approx m_{A_2} \ll  m_{H^\pm_2}\,.
\ee
The near-degeneracy of $H_1$ and $A_1$ (and $H_2$-$A_2$) enhances $Z$-mediated coannihilation in each family. 
With the large mass splitting between the two dark families, conversion processes are very efficient and deplete the abundance of the heavy DM, $H_2$, converting it into the lighter DM candidate, $H_1$.
In this scenario the conversion processes
\be 
H_2 A_2  \to Z \to H_1 A_1 \,
\ee
are also important.

\item \textbf{Scenario D} with small $\Delta, \delta_{a_i}$ and large $\delta_{c_i}$: 
\be 
m_{H_1} \approx m_{A_1} \approx m_{H_2} \approx m_{A_2} \ll m_{H^\pm_{1}}, m_{H^\pm_{2}}
\ee 
All neutral inert scalars are nearly degenerate, so coannihilation channels through the $Z$ boson can contribute significantly, reducing the abundance of DM in each family. In contrast to scenario C, the small mass splitting between the two families dampens the efficiency of the conversion processes.

\end{itemize}

In the low mass region, $m_{\rm DM} \leq m_W $, these are the only phenomenologically relevant scenarios, as the lower bound on the charged-scalar masses, $m_{H^\pm_i} > 70\GeV$ (Section~\ref{sec:constraints}), does not allow them to be close in mass to the DM candidate. For $m_{\rm DM} > m_W$, coannihilation with $H^\pm_i$ is also possible, leading to two other possible scenarios.
\begin{itemize}

\item \textbf{Scenario F} with small $\Delta, \delta_{c_i}$ and large $\delta_{a_i}$: 
\be 
m_{H_1} \approx m_{H^\pm_1} \approx m_{H_2} \approx m_{H^\pm_2} \ll m_{A_{1}}, m_{A_{2}}
\ee 
The charged states in each family are close in mass with the DM candidate, so coannihilation channels through the $W$ boson contribute significantly to reduce the abundance of DM in each family. In contrast to scenario C, the small mass splitting between the two families weakens the efficiency of the conversion processes.

\item \textbf{Scenario G} with small $\Delta, \delta_{a_i}, \delta_{c_i}$:
\be 
m_{H_1} \approx m_{H_2} \approx m_{A_1} \approx m_{A_2} \approx m_{H^\pm_1} \approx m_{H^\pm_2}
\ee
All inert scalars are nearly degenerate, so both neutral and charged coannihilation channels can contribute significantly. 

\item \textbf{Scenario H} with large $\Delta$ and small $\delta_{a_i}, \delta_{c_i}$:
\be 
m_{H_1} \approx m_{A_1} \approx m_{H^\pm_1} \ll m_{H_2} \approx m_{A_2} \approx m_{H^\pm_2}
\ee 
The lighter set of inert states is nearly degenerate, while the heavier set is effectively decoupled.
In this scenario the following processes are also important:
\be 
H_2(A_2) H^\pm_2 \to W^\pm \to H_1 H^\pm_1 \,.
\ee 

\end{itemize}

The DM phenomenology of these scenarios have been studied in Ref.~\cite{Dey:2026upcoming}. The focus of our analysis is on the interplay between the DM and the EWPT phenomenology of the model, which is presented in the following sections.

\section{EWPT in the \texorpdfstring{$\Z_2\times \Z_2$}{Z2 × Z2}-symmetric I(2+1)HDM}
\label{sec:PT}

In this section, we investigate the thermal evolution of the scalar 
potential and identify regions of the parameter space that support 
strongly first-order phase transitions (SFOPTs), while ensuring that 
the phenomenologically relevant vacuum configuration 
\texttt{\,00v\,} is realised at zero temperature. 

The presence of two inert doublets introduces additional bosonic 
degrees of freedom and scalar interactions that can substantially 
modify the dynamics of electroweak symmetry breaking. In particular, 
the mass hierarchy within and between the two inert families, as 
well as their interactions with the active doublet and with each 
other, can influence both the strength of the EWPT and the sequence 
of symmetry breaking.

We first examine the one-loop finite-temperature effective 
potential to develop a qualitative understanding of these effects. 
We subsequently employ dimensional reduction and evaluate the 
effective potential at two-loop order to investigate the thermal 
histories associated with the benchmark scenarios introduced in 
Section~\ref{sec:DM}.

\subsection{One-loop potential and physical expectations}
\label{sec:PT_one_loop}

The one-loop finite-temperature effective potential can be written 
schematically as~\cite{Quiros:1999jp}
\begin{align}
V_{\mathrm{eff}}(v_i,T)
=
V_0(v_i)
+V_{\mathrm{CW}}(v_i)
+\Delta V_T(v_i,T)
+V_{\mathrm{ring}}(v_i,T),
\end{align}
where $v_i$ denote the scalar background fields, $V_0$ is the 
tree-level potential, $V_{\mathrm{CW}}$ is the zero-temperature 
Coleman--Weinberg contribution, $\Delta V_T$ contains the 
finite-temperature corrections, and $V_{\mathrm{ring}}$ accounts 
for the resummation of bosonic zero modes.

In the $\overline{\mathrm{MS}}$ renormalisation scheme, the 
Coleman--Weinberg contribution takes the form
\begin{align}
V_{\mathrm{CW}}(v_i)
=
\sum_j
\frac{(-1)^{F_j}n_j}{64\pi^2}
M_j^4(v_i)
\left[
\ln\left(\frac{M_j^2(v_i)}{Q^2}\right)-c_j
\right],
\end{align}
where $M_j(v_i)$ denotes the field-dependent mass of particle 
species $j$, $n_j$ counts its degrees of freedom, and $F_j=0\,(1)$ 
for bosons (fermions). Here, $Q$ is the renormalisation scale and 
$c_j$ are the corresponding subtraction constants.

The finite-temperature contribution is given by
\begin{align}
\Delta V_T(v_i,T)
=
\frac{T^4}{2\pi^2}
\left[
\sum_b n_b J_B
\left(\frac{M_b^2(v_i)}{T^2}\right)
-
\sum_f n_f J_F
\left(\frac{M_f^2(v_i)}{T^2}\right)
\right],
\end{align}
with the bosonic and fermionic thermal functions defined as
\begin{align}
J_{B/F}(y^2)
=
\int_0^\infty dx\,x^2
\ln\left(1\mp e^{-\sqrt{x^2+y^2}}\right),
\end{align}
respectively.

To gain analytical insight into the mechanisms governing the 
strength of the EWPT, we initially restrict the discussion to 
the active-doublet direction, $v_1=v_2=0$, with $v_3$ as the 
only non-zero background field. This configuration describes 
one-step transitions directly from the electroweak-symmetric 
phase to the phenomenologically relevant \texttt{\,00v\,} phase. 
The more general case of multi-step transitions involving 
non-zero inert-doublet background fields will be addressed 
in the numerical analysis.

The qualitative dependence of the transition strength on the 
bosonic contributions can be illustrated by parametrising 
the effective potential along the active-doublet direction as~\cite{Quiros:1999jp}
\begin{align}
V_{\mathrm{eff}}(v_3,T)
\simeq
D(T^2-T_0^2)v_3^2
-ETv_3^3
+\frac{\widetilde{\lambda}}{4}v_3^4,
\label{eq:PT_polynomial_potential}
\end{align}
where $D$, $E$ and $\widetilde{\lambda}$ are effective 
coefficients, and $T_0$ denotes the temperature at which 
the quadratic coefficient vanishes.

In this approximation, the degeneracy condition between the 
symmetric and broken minima at the critical temperature 
$T_c$ yields~\cite{Quiros:1999jp}
\begin{align}
\frac{v_3(T_c)}{T_c}
=
\frac{2E}{\widetilde{\lambda}},
\qquad
T_c^2
=
\frac{T_0^2}
{1-E^2/(D\widetilde{\lambda})}.
\label{eq:PT_analytic_strength}
\end{align}

At tree-level, the quartic coupling along the active-doublet 
direction is fixed by the measured Higgs boson mass,
\begin{align}
\lambda_{33}=\frac{m_h^2}{2v^2},
\end{align}
while $\widetilde{\lambda}$ receives radiative and thermal 
corrections. In the limit in which these corrections are 
small, the enhancement of the transition strength is 
predominantly associated with an increase in the coefficient 
$E$, to which the additional inert scalars can contribute.

We emphasise that Eq.~(\ref{eq:PT_polynomial_potential}) 
provides a qualitative description of a thermally generated 
barrier along a single field direction. In particular, it 
does not capture barriers separating minima along different 
scalar field directions.
Such barriers do not require the cubic term:
they can arise already from the tree-level structure of the potential supplemented by the
leading thermal masses, as is the case for transitions between an inert-doublet phase and the
\texttt{\,00v\,} phase.


Along the active-doublet direction, the tree-level potential 
reduces to
\begin{align}
V_0(v_3)
=
-\frac{\mu_3^2}{2}v_3^2
+\frac{\lambda_{33}}{4}v_3^4.
\end{align}

The additional inert scalars modify the effective potential 
through their field-dependent masses, which can be expressed as
\begin{align}
M_{S_i}^2(v_3)
=
-\mu_i^2+\kappa_{S_i}v_3^2,
\qquad i=1,2,
\label{eq:PT_field_dependent_masses}
\end{align}
where $S_i=H_i,A_i,H_i^\pm$ denotes the scalar species belonging 
to the $i$th inert doublet. The corresponding coefficients are
\begin{align}
\kappa_{H_1}&=\Lambda_3,
&
\kappa_{A_1}&=\overline{\Lambda}_3,
&
\kappa_{H_1^\pm}&=\frac{\lambda_{31}}{2},
\nonumber\\
\kappa_{H_2}&=\Lambda_2,
&
\kappa_{A_2}&=\overline{\Lambda}_2,
&
\kappa_{H_2^\pm}&=\frac{\lambda_{23}}{2}.
\label{eq:PT_kappa_couplings}
\end{align}

The role of the additional bosonic degrees of freedom in 
generating a potential barrier can be understood from the 
high-temperature expansion of the bosonic thermal function, 
which contains the contribution
\begin{align}
\Delta V_T^{(b)}(v_3,T)
\supset
-\frac{n_bT}{12\pi}
\left[M_b^2(v_3)\right]^{3/2}.
\label{eq:PT_cubic_term}
\end{align}
For bosonic species whose masses are predominantly generated 
by the background field, this contribution can give rise to 
a cubic dependence on $v_3$, thereby creating 
the barrier separating the electroweak-symmetric and broken 
phases. Its quantitative importance depends on the corresponding 
scalar couplings, the field-independent mass parameters and 
the thermal screening effects incorporated through resummation.

\subsubsection*{The role of the Higgs-portal couplings and 
intra-doublet mass splittings}

The coefficients in Eq.~(\ref{eq:PT_kappa_couplings}) can be 
expressed in terms of the physical masses and Higgs-portal 
couplings introduced in Section~\ref{sec:parameters}. For the 
first inert doublet, we obtain
\begin{align}
\kappa_{H_1}
&=
\Lambda_3,
\nonumber\\
\kappa_{A_1}
&=
\Lambda_3+
\frac{m_{A_1}^2-m_{H_1}^2}{v^2},
\nonumber\\
\kappa_{H_1^\pm}
&=
\Lambda_3+
\frac{m_{H_1^\pm}^2-m_{H_1}^2}{v^2},
\label{eq:PT_kappa_physical_1}
\end{align}
while for the second inert doublet,
\begin{align}
\kappa_{H_2}
&=
\Lambda_2,
\nonumber\\
\kappa_{A_2}
&=
\Lambda_2+
\frac{m_{A_2}^2-m_{H_2}^2}{v^2},
\nonumber\\
\kappa_{H_2^\pm}
&=
\Lambda_2+
\frac{m_{H_2^\pm}^2-m_{H_2}^2}{v^2}.
\label{eq:PT_kappa_physical_2}
\end{align}

These expressions illustrate that the contributions of the 
inert scalars to the finite-temperature effective potential 
are governed not only by the Higgs-portal couplings of the 
DM candidates, $\Lambda_2$ and $\Lambda_3$, but also by the 
mass splittings between the DM candidates and their respective 
neutral and charged partners.

At fixed DM masses and Higgs-portal couplings, increasing 
$\delta_{a_i}$ or $\delta_{c_i}$ increases the corresponding 
coefficient $\kappa_{S_i}$. Provided that the relevant scalar 
species remain thermally active, this can enhance their 
contributions to the potential barrier. Consequently, even 
when the Higgs-portal couplings of the DM candidates are 
small, their heavier inert partners may have sizeable 
interactions with the active doublet and contribute to the 
strength of the EWPT.

\subsubsection*{The role of the inter-doublet mass splitting}

A distinctive feature of the I(2+1)HDM is the possibility 
of obtaining simultaneous contributions to the EWPT from 
two independent inert scalar families. Their relative 
importance is sensitive to the inter-doublet mass splitting,
$\Delta=m_{H_2}-m_{H_1}$.

At fixed $m_{H_1}$, intra-doublet splittings and 
Higgs-portal couplings, increasing $\Delta$ raises the 
zero-temperature masses of the second inert family. In 
terms of Eq.~(\ref{eq:PT_field_dependent_masses}), this 
corresponds to a larger field-independent term 
$-\mu_2^2=m_{H_2}^2-\Lambda_2v^2$, while the 
field-dependent coefficients $\kappa_{S_2}$ are 
unchanged. The thermal contribution of the second 
family can therefore become suppressed, reducing the 
sensitivity of the transition strength to $\Lambda_2$.

Indeed, for $M_b/T\gg1$, the bosonic thermal function is 
Boltzmann suppressed and the high-temperature expansion 
leading to Eq.~(\ref{eq:PT_cubic_term}) is no longer 
applicable. This suppresses the explicit thermal contribution 
of sufficiently heavy scalar species, although their 
zero-temperature radiative corrections need not vanish. 
In the dimensionally reduced description of 
Section~\ref{sec:PT_two_loop}, such heavy species 
contribute through the matching relations.

Conversely, a smaller inter-doublet mass splitting can 
allow both inert families to remain thermally active during 
the transition. The simultaneous contributions from the 
two inert doublets then enhance the strength of the 
EWPT relative to scenarios with a more hierarchical 
inert spectrum.

\subsubsection*{The role of the dark-sector quartic couplings}

The quartic couplings governing interactions entirely within 
the dark sector, including the conversion coupling $\Lambda_1$, 
play a qualitatively different role from that of the 
Higgs-portal couplings.

Along the active-doublet direction, these interactions 
do not enter the tree-level potential or the tree-level 
field-dependent scalar masses. At one loop, their effects on a one-step 
transition therefore arise only indirectly, through the 
thermal masses of the inert scalars and through 
renormalisation group evolution. In the two-loop 
dimensionally reduced treatment of 
Section~\ref{sec:PT_two_loop}, they additionally enter 
the matching relations and the two-loop contributions 
to the effective potential.

Their relevance becomes more apparent in multi-step thermal 
histories involving intermediate phases with non-zero 
inert-doublet background fields. In such configurations, 
the dark-sector quartic couplings enter the tree-level 
potential explicitly and can modify the relative depths 
of competing minima, the barriers separating them, and 
the sequence of symmetry breaking.

Consequently, these interactions can influence not only the 
strength of the transition but also the number of steps 
through which the phenomenologically relevant electroweak 
vacuum is established. A dedicated numerical investigation 
of the sensitivity of the PT dynamics to the dark-sector 
quartic couplings is presented in 
Appendix~\ref{sec:DarkCouplings}.

\subsection{Dimensional reduction and numerical setup}
\label{sec:PT_two_loop}

While the one-loop analysis provides qualitative insight into 
the mechanisms governing the EWPT, a quantitative determination 
of the strength and thermal history of the transition requires 
a more systematic treatment of higher-order thermal corrections. 
In particular, higher-order contributions can become important 
in the vicinity of the critical temperature, where the relevant 
scalar and gauge modes may become light. The importance of 
two-loop corrections in determining the properties of 
electroweak PTs has been demonstrated in several extended 
scalar sectors~\cite{Laine:2017hdk,Niemi:2024vzw}.

We employ the framework of dimensional reduction~\cite{Kajantie:1995dw}, in which 
the hierarchy of thermal scales is exploited to construct 
a sequence of EFTs describing 
the relevant infrared dynamics. In the imaginary-time 
formalism, bosonic and fermionic fields are decomposed into 
discrete Matsubara modes~\cite{Matsubara:1955ws}. The non-zero bosonic modes and 
all fermionic modes are associated with the hard thermal 
scale of order $\pi T$ and can be integrated out, yielding 
a three-dimensional EFT for the bosonic zero modes. The 
effects of the integrated-out degrees of freedom are encoded 
in temperature-dependent masses and couplings.

The resulting EFT provides a systematic organisation of the 
perturbative expansion and incorporates the resummation of 
thermal mass corrections through the matching procedure. In a second step, we integrate out the zero modes of the temporal components of the gauge fields (the adjoint scalars), which are associated with the soft scale $gT$, obtaining an EFT at the softer scale.

We use \texttt{DRalgo} v1.3~\cite{Ekstedt:2022bff}, together with 
\texttt{GroupMath} v1.1.3~\cite{Fonseca:2020vke}, to generate the matching relations, 
renormalisation group equations (RGEs) and effective potential to order $\lambda^2$.
The matching procedure includes two-loop corrections to 
the scalar mass parameters and one-loop corrections to 
the couplings. The effective potential of the resulting 
three-dimensional EFT is evaluated at two-loop order, 
\textit{i.e.}, including two-loop vacuum diagrams of the 3D theory 
built from the resummed thermal masses and couplings. 
Its thermal evolution is investigated numerically 
using \texttt{BLOOP} v1.0~\cite{Keus:2026bloop}.

The four-dimensional couplings are evolved to the 
renormalisation scale
\begin{align}
\bar{\mu}=4\,\pi T e^{-\gamma_E},
\end{align}
where $\gamma_E$ is the Euler--Mascheroni constant. The 
hard-to-soft and soft-to-softer matching relations 
are evaluated at the scale $T$. These choices are made 
to minimise the logarithmic contributions entering the 
matching relations and effective potential.

\subsubsection*{Numerical minimisation and consistency conditions}
Unlike the analytical discussion in 
Section~\ref{sec:PT_one_loop}, where the background field 
was restricted to the active-doublet direction, the numerical 
analysis allows all three doublets to develop non-zero 
background fields. We consider real, electrically neutral 
field configurations of the form
\begin{align}
\phi_i
=
\frac{1}{\sqrt{2}}
\begin{pmatrix}
0\\
v_i
\end{pmatrix},
\qquad i=1,2,3,
\end{align}
where $v_i$ are now the canonically normalised 
three-dimensional background fields with mass dimension 
$1/2$.

Using the gauge and discrete symmetries of the scalar 
potential, the numerical minimisation can be restricted 
to non-negative values of the background fields. The 
field-space search is performed over the interval
\begin{align}
v_{1,2,3}\in(10^{-4},60)\,\GeV^{1/2},
\end{align}
where a small positive numerical lower bound is used 
to represent vanishing background fields.

The minimisation is performed using the \texttt{BOBYQA} 
and \texttt{DIRECT} routines implemented in the 
\texttt{NLopt} library~\cite{NLopt}. The thermal evolution 
of the potential is investigated over the temperature 
interval
\begin{align}
T\in[60,400]\,\GeV,
\end{align}
with a temperature step size of $\Delta T=0.1\,\GeV$.

The numerical minimisation is performed on the real part 
of the effective potential, while its imaginary part 
is monitored as a consistency check. We retain only 
parameter points satisfying the following conditions:
\begin{itemize}
\item The imaginary part of the effective potential 
is sufficiently suppressed at the minima on either 
side of the transition,
\begin{align}
\left|
\frac{\mathrm{Im}(V_{\mathrm{eff}})}
 {\mathrm{Re}(V_{\mathrm{eff}})}
\right|<10^{-8}.
\end{align}

\item At the lowest temperature considered, 
$T=60\,\GeV$, the global minimum corresponds to 
the phenomenologically relevant configuration 
$(0,0,v_3)$.

\item All particle masses at the transition 
remain below the hard thermal scale, $\pi T$.
\end{itemize}

The last requirement constitutes a consistency check 
on the hierarchy of scales underlying dimensional reduction. 
It does not, however, guarantee that the truncation of the 
effective theory to the retained operators provides a 
quantitatively reliable description throughout the parameter 
space. In particular, higher-dimensional operators may 
become relevant in regions characterised by sizeable scalar 
couplings or large background field values~\cite{Chala:2025oul,Gould:2019qek,Kajantie:1995dw}. The systematic inclusion of higher-dimensional operators is beyond the scope of the present analysis and is deferred to an upcoming publication.

\subsubsection*{Benchmark scenarios and parameter sampling}

To investigate the dependence of the PT dynamics on the 
inert scalar mass spectrum, we consider the benchmark 
scenarios introduced in Section~\ref{sec:DM}. The numerical values of the 
mass ranges and splittings for the two scenarios discussed in detail below 
are collected in Table~\ref{table:PTBenchmarks}. 

\begin{table}[t]
\centering
\begin{tabular}{|c|c|c|c|c|c|c|}
\hline
Scenario 
& $m_{H_1}$ 
& $\Delta$ 
& $\delta_{a_1}$ 
& $\delta_{a_2}$ 
& $\delta_{c_1}$ 
& $\delta_{c_2}$ \\
\hline 
A    & 46-100  & 80 & 85   & 85   & 90   & 90  \\
\hline 
B   & 46-100 & 5   & 100  & 100  & 105  & 105 \\
\hline 
C    & 46-100 & 100 & 5    & 5    & 90   & 10  \\
\hline 
D    & 46-100 & 5   & 10   & 10   & 100  & 100 \\
\hline 
E    & 80-150 & 100 & 90   & 15   & 10   & 10  \\
\hline 
F  & 80-150 & 5   & 90   & 100  & 10   & 15  \\
\hline 
G    & 80-150 & 80  & 5    & 5    & 10   & 10  \\
\hline 
H    & 80-150 & 5   & 5    & 5    & 10  & 10   \\
\hline 
\end{tabular}\\[-2mm]
\caption{Scalar mass ranges and fixed mass splittings 
defining the benchmark scenarios considered in the 
EWPT analysis. All dimensionful quantities are given 
in $\GeV$.}
\label{table:PTBenchmarks}
\end{table}

For each benchmark scenario, we sample $7.5\times10^5$ 
parameter points, imposing the theoretical constraints 
discussed in Section~\ref{sec:constraints}. In the initial 
scans, the three couplings $\Lambda_1$, $\Lambda_2$ and 
$\Lambda_3$ are independently varied over the interval
\begin{align}
\Lambda_{1,2,3}\in[-0.2,0.2],
\end{align}
while the remaining dark-sector quartic couplings, 
$\lambda_{11}$, $\lambda_{22}$, $\lambda_{12}$ and 
$\lambda'_{12}$, are fixed to distinct values close 
to $0.1$.

This initial choice allows us to isolate the dependence 
of the PT dynamics on the scalar mass spectrum and the 
three phenomenologically relevant couplings $\Lambda_i$. 
The consequences of varying the remaining dark-sector 
quartic couplings are investigated in 
Appendix~\ref{sec:DarkCouplings}, while an extended scan 
involving sizeable dark-sector interactions is presented 
in Section~\ref{sec:DD_conversion}.

The experimental constraints are subsequently imposed 
on the PT results, allowing us to establish the extent 
to which the regions supporting strong transitions 
remain phenomenologically viable.

\subsubsection*{Characterisation of the phase transitions}

For each parameter point, we follow the evolution of 
the minima of the effective potential as the temperature 
decreases. A first-order transition is identified through 
the coexistence of distinct degenerate minima at the 
critical temperature $T_c$.

To characterise the strength of the transition, we define
\begin{align}
\mathcal{S}
\equiv
\frac{\Delta v}{\sqrt{T_c}}
=
\frac{
\Delta\sqrt{v_1^2+v_2^2+v_3^2}
}{\sqrt{T_c}},
\label{eq:PT_strength}
\end{align}
where $\Delta v$ denotes the discontinuity in the 
magnitude of the scalar background field between the 
two phases. The factor of $\sqrt{T_c}$ accounts for 
the mass dimension of the canonically normalised 
three-dimensional background fields.

We adopt $\mathcal{S}>1$ as the conventional diagnostic of a 
SFOPT. We note that the quantity defined in 
Eq.~(\ref{eq:PT_strength}) is gauge dependent and 
should therefore be regarded as a perturbative measure 
of the transition strength, rather than a physical 
observable. Issues associated with the gauge dependence 
and perturbative determination of the transition 
properties have been discussed, for 
example, in Refs.~\cite{Laine:2017hdk,Niemi:2024vzw}.

Furthermore, the transition strength is evaluated at 
the critical temperature rather than the nucleation 
temperature. The latter is more directly relevant 
for the cosmological consequences of a first-order 
PT. Nevertheless, its determination requires a 
dedicated calculation of the bubble nucleation rate, 
which becomes particularly involved in a multi-field 
system at two-loop order.

We therefore identify regions with potentially strong 
transitions, without addressing their nucleation, 
completion or GW production; nor should $\mathcal{S}>1$ 
be read as a demonstration of sphaleron suppression, 
particularly for transitions between two 
electroweak-breaking minima.

\subsection{Numerical results}
\label{sec:PT_results}

Although the benchmark scenarios listed in 
Tab.~\ref{table:PTBenchmarks} exhibit distinct DM 
phenomenologies, their PT properties show considerable 
overlap. Within the parameter ranges investigated, the 
inter-doublet mass splitting, $\Delta$, emerges as an 
important discriminator between scenarios supporting 
strong transitions and those exhibiting considerably 
weaker transitions.

The intra-doublet mass splittings, $\delta_{a_i}$ and 
$\delta_{c_i}$, also influence the transition strength 
through their relation to the couplings between the 
active and inert doublets, as discussed in 
Section~\ref{sec:PT_one_loop}. However, their impact 
is generally less pronounced than that associated 
with $\Delta$ within the benchmark configurations 
considered here.

We therefore concentrate on scenarios A and B, which 
share the same range of $m_{H_1}$ and identical 
intra-doublet mass splittings, but differ substantially 
in their inter-doublet mass splitting. Their comparison 
allows us to isolate the impact of the mass hierarchy 
between the two inert families on the EWPT dynamics.

In the remaining benchmark scenarios, no SFOPTs were 
identified in the sampled parameter region of scenario C, 
while the strong transitions found in scenarios D and 
F--H exhibit qualitative features similar to those 
observed in scenario B.

We distinguish two classes of thermal histories. 
One-step histories proceed directly from the 
electroweak-symmetric phase to the phenomenologically 
relevant electroweak-breaking phase,
\begin{align}
(0,0,0)\longrightarrow(0,0,v_3),
\label{eq:PT_one_step_history}
\end{align}
while two-step histories involve an intermediate phase 
in which one or both inert doublets acquire non-zero 
background fields,
\begin{align}
(0,0,0)
\longrightarrow(v_1,v_2,0)
\longrightarrow(0,0,v_3).
\label{eq:PT_two_step_history}
\end{align}
In the latter case, electroweak symmetry breaking 
initially proceeds along the inert-doublet directions, 
temporarily breaking the discrete symmetries responsible 
for DM stability, and the subsequent transition to the 
active-doublet direction restores the $\Z_2\times\Z_2$ 
symmetry.

The results for scenarios A and B are presented in 
Figs.~\ref{fig:PT-scenarioA} and 
\ref{fig:PT-scenarioB}, respectively, separating 
one-step and two-step thermal histories. The transition 
strength is displayed in the $(m_{H_1},\Lambda_2)$, 
$(m_{H_1},\Lambda_3)$ and $(m_{H_1},T_c)$ planes.

Each hexagonal bin is assigned the largest value 
of $\mathcal{S}$ obtained among the parameter points contained 
within that bin. For parameter points exhibiting 
multi-step thermal histories, we retain the strength 
and critical temperature of the strongest transition. 
Only parameter points with $\mathcal{S}\geq0.6$ are displayed. 
Consequently, unpopulated regions correspond either 
to parameter configurations that fail the imposed 
constraints or to transitions with strengths below 
this threshold.

\subsubsection*{Scenario A}
Scenario A is characterised by a sizeable mass 
splitting between the two inert families, $\Delta=80\,\GeV$,
together with large intra-doublet mass splittings (see Table~\ref{table:PTBenchmarks}).

\begin{figure}[ht]
\centering
\includegraphics[width=0.47\linewidth]
{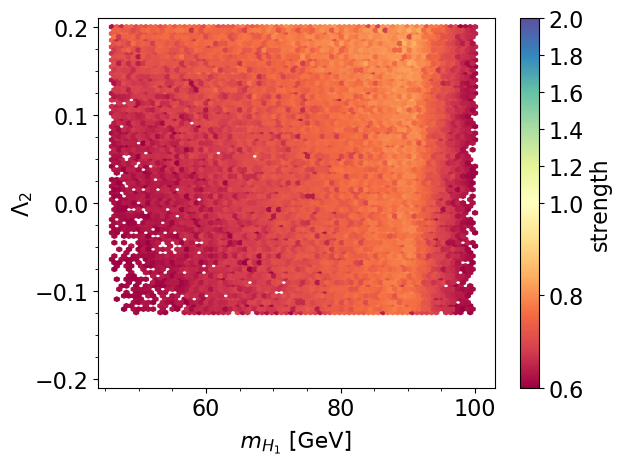}~
\includegraphics[width=0.47\linewidth]
{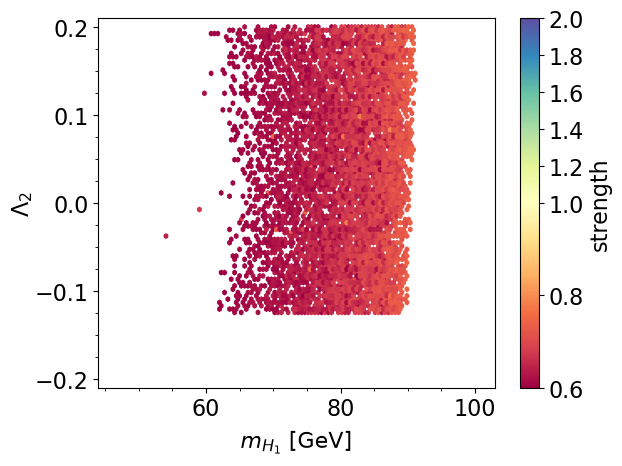}
\\[1mm]
\includegraphics[width=0.47\linewidth]
{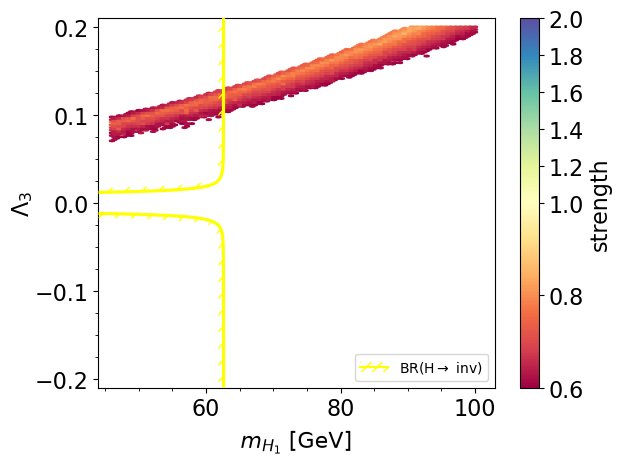}~
\includegraphics[width=0.47\linewidth]
{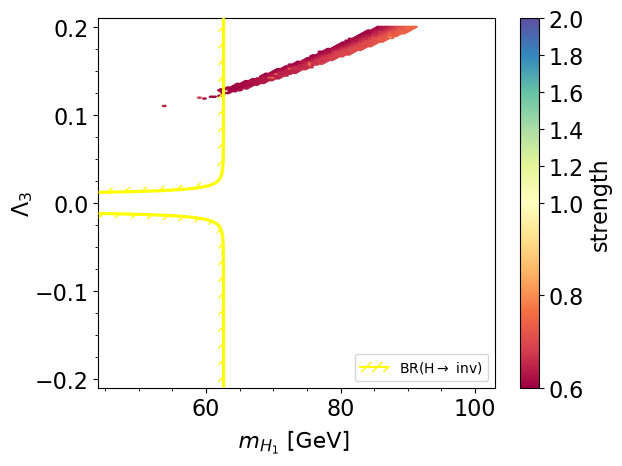}
\\[1mm]
\includegraphics[width=0.47\linewidth]
{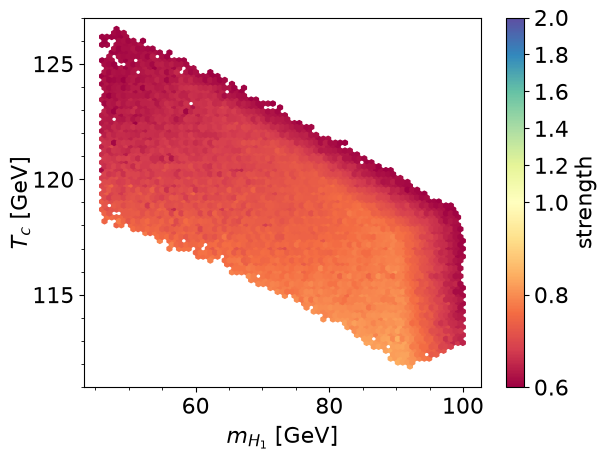}~
\includegraphics[width=0.47\linewidth]
{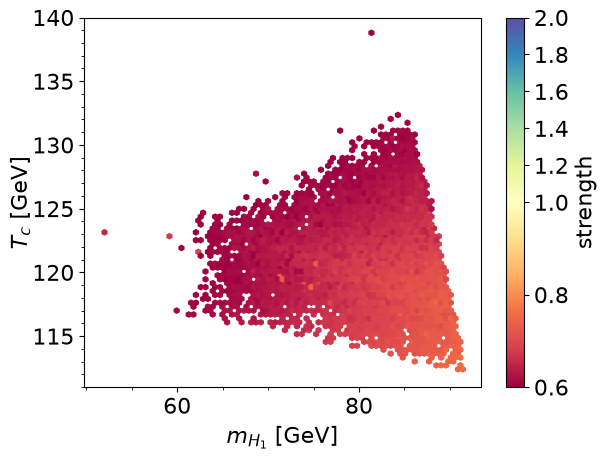}
\\[-3mm]
\caption{Transition strengths in scenario A for 
one-step (left) and two-step (right) thermal 
histories, projected onto the 
$(m_{H_1},\Lambda_2)$, 
$(m_{H_1},\Lambda_3)$ and 
$(m_{H_1},T_c)$ planes. The colour of each 
hexagonal bin indicates the largest transition 
strength obtained among the parameter points 
contained within that bin. For two-step thermal 
histories, the strongest transition is displayed. 
Only parameter points with $\mathcal{S}\geq0.6$ are shown. 
The thermal evolution is evaluated with a 
temperature step size of $0.1\,\GeV$. The hatched yellow
curve indicate the bound on $\mathrm{BR}(h\to\mathrm{inv.})$ 
of Section~\ref{sec:constraints} for $\Lambda_2=0$.}
\label{fig:PT-scenarioA}
\end{figure}

The corresponding PT strengths are presented in 
Fig.~\ref{fig:PT-scenarioA}. Within the scanned 
parameter region, neither the one-step nor the 
two-step thermal histories yield transitions 
satisfying the SFOPT criterion.

The parameter points with $\mathcal{S}\geq0.6$ are concentrated 
in a narrow region of the $(m_{H_1},\Lambda_3)$ 
plane, favouring positive values of the Higgs-portal 
coupling of the lighter DM candidate. By contrast, 
the dependence of the transition strength on 
$\Lambda_2$ is considerably weaker, particularly 
towards larger values of $m_{H_1}$.

This behaviour is consistent with the physical 
expectations discussed in 
Section~\ref{sec:PT_one_loop}. The sizeable 
inter-doublet mass splitting suppresses the 
thermal contribution of the heavier inert family, 
reducing the sensitivity of the transition to 
its interactions with the active doublet. The 
enhancement of the transition strength is therefore 
predominantly associated with the lighter inert 
family and its Higgs-portal coupling $\Lambda_3$, 
and the thermal behaviour resembles that of a model
with a single thermally relevant inert doublet.

\subsubsection*{Scenario B}
In contrast to scenario A, scenario B is characterised 
by a small inter-doublet mass splitting, $\Delta=5\,\GeV$,
while retaining the same large intra-doublet mass 
splittings (see Table~\ref{table:PTBenchmarks}). Consequently, the two inert families 
have comparable mass spectra and can both contribute 
appreciably to the finite-temperature effective 
potential.

\begin{figure}[ht]
\centering
\includegraphics[width=0.47\linewidth]
{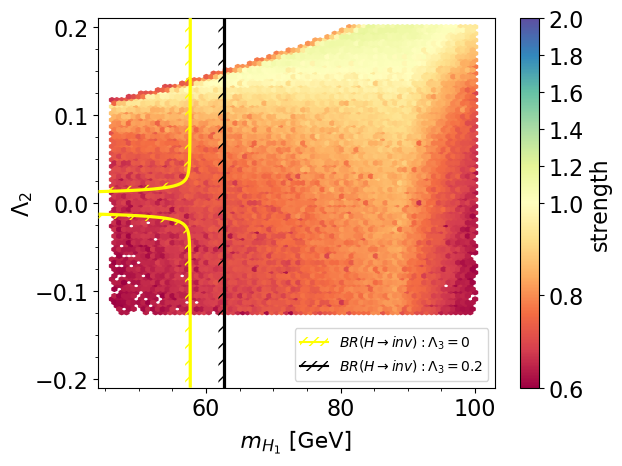}
~
\includegraphics[width=0.47\linewidth]
{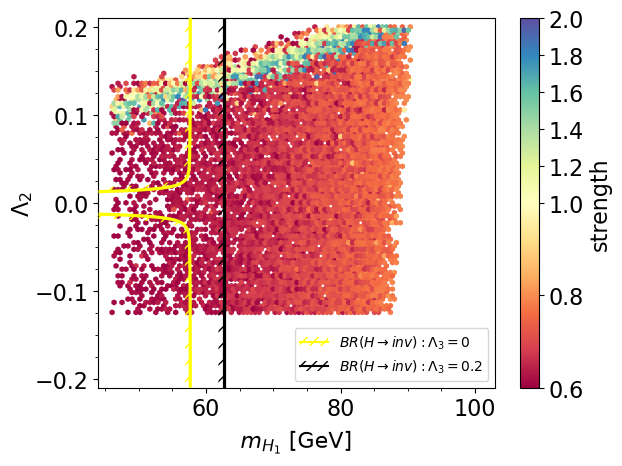}
\\[1mm]
\includegraphics[width=0.47\linewidth]
{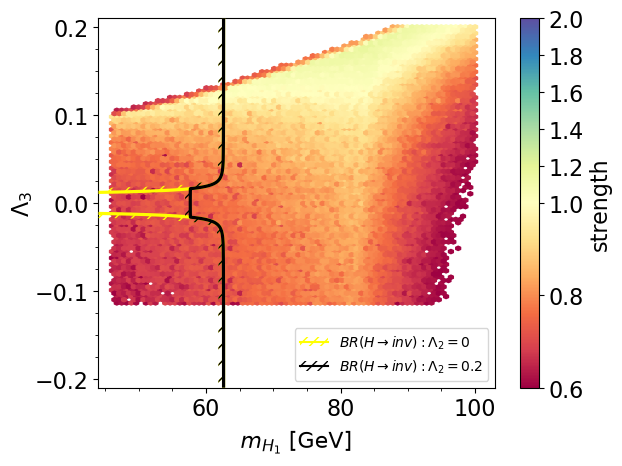}
~
\includegraphics[width=0.47\linewidth]
{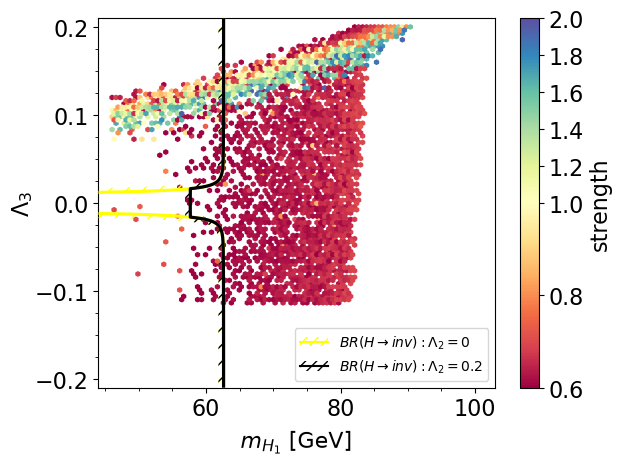}
\\[1mm]
\includegraphics[width=0.47\linewidth]
{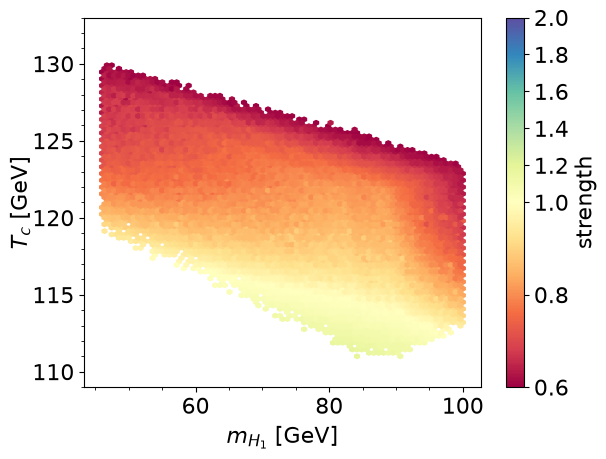}
~
\includegraphics[width=0.47\linewidth]
{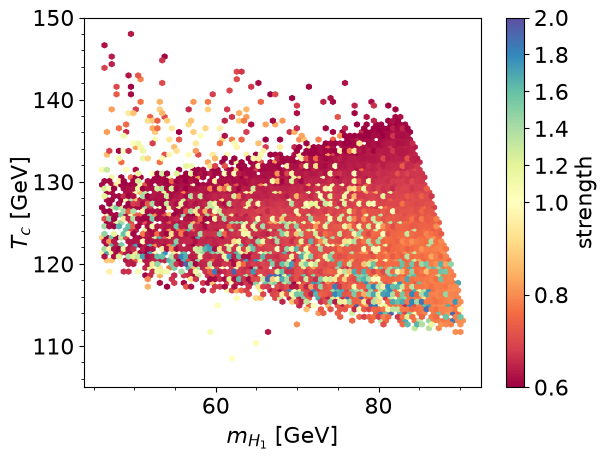}
\\[-3mm]
\caption{Transition strengths in scenario B for 
one-step (left) and two-step (right) thermal 
histories, with the same conventions as in 
Fig.~\ref{fig:PT-scenarioA}. The small mass 
splitting between the two inert families 
allows both doublets to contribute appreciably 
to the PT dynamics. 
The hatched 
curves indicate the bound on $\mathrm{BR}(h\to\mathrm{inv.})$ 
of Section~\ref{sec:constraints} for $\Lambda_2=0$ (yellow) 
and $\Lambda_2=0.2$ (black).}
\label{fig:PT-scenarioB}
\end{figure}

The corresponding results are presented in 
Fig.~\ref{fig:PT-scenarioB}. Unlike scenario A, 
scenario B supports SFOPTs in both one-step and 
two-step thermal histories, with the latter reaching 
transition strengths of approximately $\mathcal{S}\simeq2$.

For one-step histories, Eq.~(\ref{eq:PT_one_step_history}), 
the strongest transitions favour larger positive values 
of both Higgs-portal couplings, $\Lambda_2$ and 
$\Lambda_3$, and are generally associated with lower 
critical temperatures. This comparable sensitivity to 
the two couplings reflects the small mass hierarchy 
between the inert families, both of which contribute 
to the thermally generated barrier, as anticipated in 
Section~\ref{sec:PT_one_loop}.

For two-step histories, Eq.~(\ref{eq:PT_two_step_history}), 
the strongest transitions are concentrated 
near the upper boundary of the populated region 
in the $(m_{H_1},\Lambda_3)$ plane. Their dynamics 
cannot be understood solely in terms of the 
thermally generated barrier along the active-doublet 
direction. Instead, the relative depths of the 
minima along different scalar field directions 
and the barriers separating them become essential 
in determining the properties of the transition.

The strongest transitions, with $\mathcal{S}\simeq2$, 
involve sizeable background field values in both 
inert directions, which shows that the thermal 
evolution must be followed in the full neutral 
field space. These results should nevertheless be 
interpreted with caution: large background field 
values can enhance the contributions of 
higher-dimensional operators omitted from the 
dimensionally reduced EFT, and an extended analysis 
including such operators would be needed to 
establish their quantitative reliability.

The apparent maximum of the transition strength 
around $m_{H_1}\simeq80\,\GeV$ in both scenarios A 
and B should not be interpreted as an intrinsic 
feature of the model. At lower masses, the upper 
edge of the populated region in the 
$(m_{H_1},\Lambda_3)$ plane follows the global-minimum 
condition of Eq.~(\ref{eq:Lam23stab}), whose upper 
bound grows with $m_{H_1}^2/v^2$; at larger masses, 
the scan limit $\Lambda_2,\Lambda_3\leq0.2$ restricts 
the region of strong transitions that is accessible.

The comparison between scenarios A and B highlights 
a distinctive feature of the model: a less 
hierarchical inert scalar spectrum can favour 
stronger transitions by allowing both inert 
doublets to participate in the thermal dynamics. 
This effect is particularly pronounced in 
multi-step thermal histories, where the inert 
doublets can temporarily participate directly 
in electroweak symmetry breaking.

Having identified the configurations that favour 
strong transitions, we now investigate whether 
the corresponding parameter regions remain 
compatible with the experimental constraints 
on the two DM candidates.

\section{Direct detection and the viability of strong phase transitions}
\label{sec:DD_PT}
The results of Section~\ref{sec:PT} demonstrate that 
the I(2+1)HDM can accommodate strong electroweak PTs, 
particularly when both inert doublets contribute 
appreciably to the thermal evolution of the scalar 
potential. Within the benchmark spectra considered 
here, the enhancement of the transition strength 
generally favours sizeable positive values of the 
Higgs-portal couplings $\Lambda_2$ and $\Lambda_3$.

However, these same couplings mediate the elastic 
scattering of the DM candidates off nuclei through 
Higgs exchange. The regions of parameter space 
supporting strong transitions are therefore subject 
to stringent constraints from DM direct-detection 
(DD) experiments.

In this section, we investigate the interplay between 
these two requirements, concentrating on scenario B, 
which provides one of the most favourable benchmark 
configurations for accommodating a SFOPT. The 
qualitative features of the following discussion 
are also relevant to other benchmark scenarios 
with comparable inert scalar spectra.

\subsection{Direct-detection constraints}
\label{sec:DD_scenario_B}

As discussed in Section~\ref{sec:constraints}, we 
only require the two inert scalars not to exceed the 
observed DM abundance, Eq.~(\ref{eq:planck-relic}), 
allowing for additional DM components beyond the 
framework considered here. Their contributions to the 
DD signal are weighted by the fractions $\xi_i$ of 
Eq.~(\ref{eq:DD_fractions}), whose denominator is the 
total observed DM abundance rather than the combined 
abundance of the two inert scalars.

At tree-level, the spin-independent DM--nucleon 
scattering cross sections are mediated by Higgs 
exchange and exhibit the following dependence 
on the Higgs-portal couplings:
\begin{align}
\sigma^{\rm SI}_{H_1N}
&\propto\Lambda_3^2,
&
\sigma^{\rm SI}_{H_2N}
&\propto\Lambda_2^2,
\label{eq:DD_portal_scaling}
\end{align}
with additional dependence on the DM masses 
and the nucleon matrix elements.

The predicted nuclear recoil spectrum receives 
contributions from both stable species,
\begin{align}
\frac{dR}{dE_R}
=
\sum_{i=1}^{2}
\xi_i
\left.
\frac{dR_i}{dE_R}
\right|_{\xi_i=1},
\label{eq:DD_recoil_spectrum}
\end{align}
where $E_R$ denotes the nuclear recoil energy, 
and the individual contributions are evaluated 
for the corresponding DM masses and scattering 
cross sections.

For a fixed DM mass, the contribution of a 
given species to the DD signal therefore scales 
as $\xi_i\Lambda_j^2$, where $\Lambda_j$ is the 
corresponding Higgs-portal coupling. A suppressed 
relic abundance relaxes the upper bound on the 
magnitude of the portal coupling according to
\begin{align}
|\Lambda_j|_{\rm max}
\propto
\frac{1}{\sqrt{\xi_i}},
\label{eq:DD_coupling_scaling}
\end{align}
when the contribution of the other species 
to the recoil signal is neglected or held fixed.

For example, a DM species accounting for only 
$1\%$ of the observed DM abundance can, at fixed 
mass and for the same scattering-rate limit, 
accommodate a Higgs-portal coupling up to one 
order of magnitude larger than that of a species 
accounting for the entire observed abundance.

However, the relic fractions are not independent 
input parameters. They are determined by the 
coupled freeze-out dynamics, involving annihilation 
and co-annihilation into SM particles as well as 
conversion processes between the two inert 
families. In particular, the dark-sector quartic 
interactions provide additional freedom in 
determining the relative relic abundances without 
directly modifying the tree-level DM--nucleon 
scattering amplitudes.

We calculate the relic abundances of the two 
DM candidates using \texttt{micrOMEGAs} 
7.1.1~\cite{Belanger:2026asz} and confront the 
resulting abundance-rescaled DD predictions 
with the strongest exclusion limits~\cite{LZ:2024zvo} included in \texttt{micrOMEGAs} 
7.1.1).

\begin{figure}[ht]
\centering
\includegraphics[width=\textwidth]
{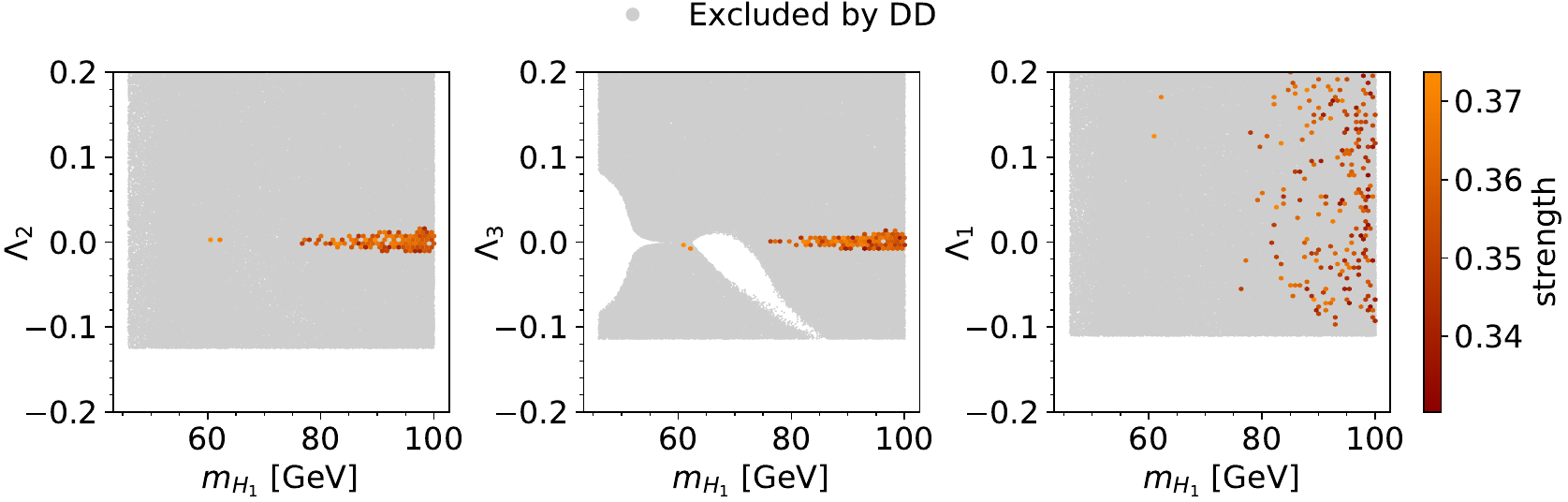}
\\[-2mm]
\caption{Transition strengths associated with 
the parameter points of scenario B after 
imposing the DD constraints, projected onto 
the $(m_{H_1},\Lambda_2)$, 
$(m_{H_1},\Lambda_3)$ and 
$(m_{H_1},\Lambda_1)$ planes. Grey points 
correspond to excluded parameter configurations, 
while the colour of the DD-allowed points 
indicates the corresponding transition 
strength $\mathcal{S}$. Unpopulated regions arise 
from DM overproduction and the theoretical 
constraints on the scalar potential. None 
of the surviving parameter points satisfies 
the SFOPT criterion.}
\label{fig:scenario_B_DD_PT}
\end{figure}

Fig.~\ref{fig:scenario_B_DD_PT} illustrates the 
impact of the DD constraints on scenario B. 
The surviving parameter points are concentrated 
in regions with small magnitudes of both 
Higgs-portal couplings. By contrast, the 
conversion coupling $\Lambda_1$ remains 
considerably less restricted over the scanned 
interval.

This difference can be understood from the 
fact that $\Lambda_1$ does not enter the 
tree-level DM--nucleon scattering amplitudes. 
Its impact on DD arises indirectly through 
its contribution to the conversion processes 
that determine the relative abundances of 
the two DM candidates.

Fig.~\ref{fig:scenario_B_DD_PT} also shows the
transition strengths associated with the 
surviving parameter points.
The DD constraints 
have a substantial impact on the viability of 
strong transitions, reducing the attainable 
strength to approximately
\begin{align}
\mathcal{S}\simeq0.33\text{--}0.37.
\end{align}
Consequently, none of the parameter points 
retained in this initial scan satisfies the 
SFOPT criterion, despite allowing the combined 
relic abundance of the two inert scalars to 
lie below the observed DM abundance.

Within the surviving parameter region, the 
transition strength exhibits only a mild 
dependence on the Higgs-portal couplings. 
This behaviour is consistent with the 
suppression of the portal interactions by 
the DD constraints and the correspondingly 
greater relative importance of the 
electroweak gauge contributions to the 
transition dynamics.

To investigate this behaviour, we perform 
a representative sensitivity test around 
a benchmark point with $\mathcal{S}\simeq0.33$, 
individually varying the model input 
parameters and the electroweak gauge 
couplings by $\pm 20\%$. Variations of the 
scalar-sector input parameters and the 
hypercharge gauge coupling yield changes 
in the transition strength of at most 
approximately $10\%$. By contrast, varying 
the $SU(2)_L$ gauge coupling induces changes 
of approximately $50\%$.

Although this comparison is restricted to 
a representative parameter point, it 
suggests that the transition dynamics 
within this region are predominantly 
sensitive to the $SU(2)_L$ gauge interactions, 
rather than to the Higgs-portal interactions 
that govern the enhancement of the transition 
in the unconstrained parameter space.

The interpretation of these small values 
of $\mathcal{S}$ requires particular caution. In the 
vicinity of a weak transition, the infrared 
sensitivity of the scalar and gauge sectors 
can compromise the reliability of the 
perturbative expansion. In particular, the 
infrared problem associated with the 
non-Abelian magnetic sector cannot be 
resolved within conventional perturbation 
theory~\cite{Linde:1980ts}.

Non-perturbative investigations of extended 
scalar sectors have demonstrated the 
importance of lattice calculations in 
establishing the nature of the transition 
in such regions~\cite{Niemi:2024axp}. We 
therefore interpret the results of 
Fig.~\ref{fig:scenario_B_DD_PT} as an absence 
of viable strong transitions within the 
scanned parameter region, rather than as 
conclusive evidence for weakly first-order 
transitions.

These results motivate a more targeted 
investigation of mechanisms that suppress 
the DD signal while retaining sizeable 
Higgs-portal interactions. We consider 
two possibilities: resonantly enhanced 
annihilation through the SM Higgs boson 
and enhanced conversion between the 
two inert families.

\subsection{The Higgs-resonance region}
\label{sec:DD_resonance}
The first possibility for accommodating larger 
Higgs-portal couplings while satisfying the DD 
constraints is to exploit resonantly enhanced 
DM annihilation in the vicinity of the Higgs 
resonance,
\begin{align}
m_{H_1}\simeq\frac{m_h}{2}.
\end{align}
In this region, annihilation of the lighter DM 
candidate through an $s$-channel Higgs boson 
can become particularly efficient,
\begin{align}
H_1H_1\to h^*
\to {\rm SM}\,{\rm SM}.
\end{align}

The resonant enhancement of the annihilation 
cross section suppresses the thermal relic 
abundance of $H_1$ and, consequently, its 
contribution to the nuclear recoil signal. 
Since elastic DM--nucleon scattering proceeds 
through a $t$-channel Higgs exchange and does 
not experience a corresponding resonant 
enhancement, larger values of $\Lambda_3$ 
can be accommodated without violating the 
DD constraints.

\begin{figure}[ht]
\centering
\includegraphics[width=\textwidth]
{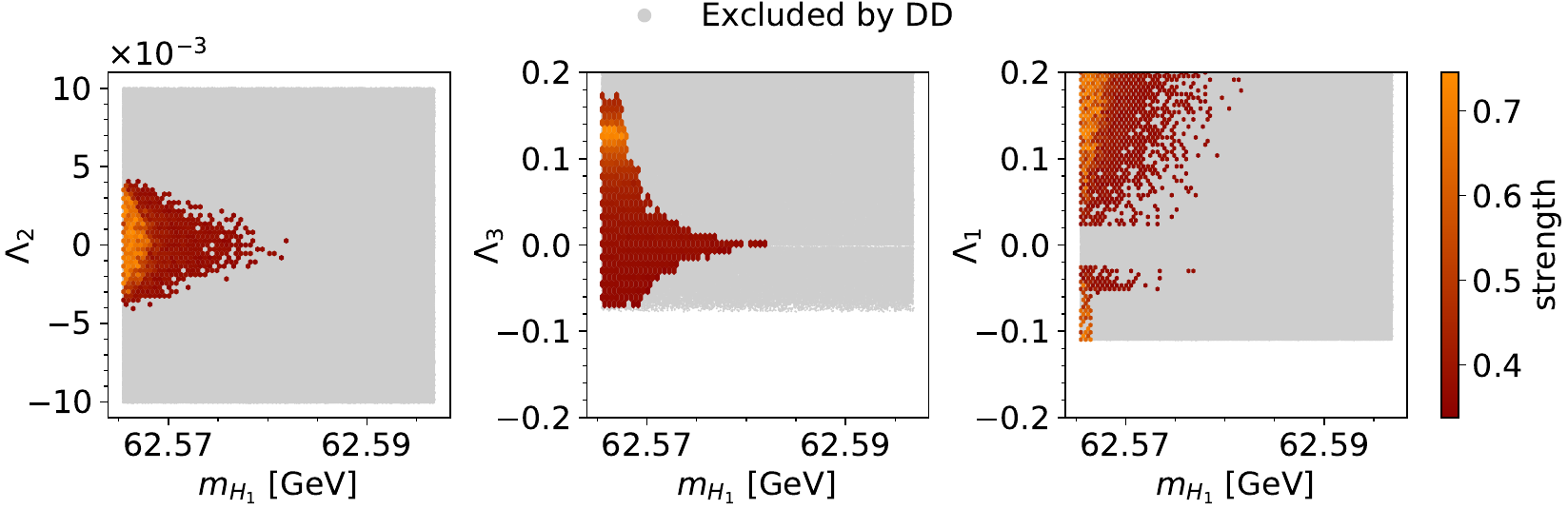}
\\
\caption{Dedicated scan of scenario B in the 
vicinity of the $H_1$ Higgs resonance. Grey 
points are excluded by the DD constraints, 
while coloured hexagonal bins contain 
surviving parameter points, with the colour 
indicating the largest transition strength 
obtained within each bin. The resonant 
enhancement of the $H_1$ annihilation cross 
section allows for larger values of 
$\Lambda_3$. The vertical range of the 
$(m_{H_1},\Lambda_2)$ projection is reduced 
to resolve the surviving parameter region. 
Unpopulated regions arise from DM 
overproduction and the theoretical 
constraints, with the large negative 
coupling regions restricted by the 
boundedness-from-below conditions.}
\label{fig:scenario_B_resonance}
\end{figure}

To investigate the extent to which this 
mechanism can enhance the EWPT strength, 
we perform a dedicated scan of scenario B 
in the vicinity of the $H_1$ Higgs resonance. 
The resulting parameter space and corresponding 
transition strengths are presented in 
Fig.~\ref{fig:scenario_B_resonance}.

The resonant suppression of the $H_1$ relic 
abundance opens a region of parameter 
space characterised by appreciably larger 
positive values of $\Lambda_3$, while the 
Higgs-portal coupling of the second DM 
candidate, $\Lambda_2$, remains strongly 
constrained.

Consequently, the first inert doublet can 
contribute more significantly to the 
finite-temperature effective potential. 
The transition strength increases with 
$\Lambda_3$, reaching values of approximately 
$\mathcal{S}\simeq0.7$, compared with $\mathcal{S}\simeq0.33$--$0.37$ 
obtained after imposing the DD constraints 
in the initial scan of scenario B.

Although resonantly enhanced annihilation 
partially alleviates the tension between 
the DD constraints and the EWPT strength, 
it does not yield transitions satisfying 
the SFOPT criterion within the parameter 
region investigated. In particular, the 
suppression of the $H_1$ abundance alone 
does not generally allow both inert 
doublets to retain sizeable Higgs-portal 
couplings.

This motivates an alternative mechanism 
that exploits the interactions between 
the two inert families to modify their 
relative relic abundances, without relying 
on the resonant enhancement of annihilation 
through the SM Higgs boson.

\subsection{Enhanced conversion and large dark-sector couplings}
\label{sec:DD_conversion}

A distinctive feature of the 
$\Z_2\times\Z_2$-symmetric I(2+1)HDM is the 
possibility of modifying the relative 
abundances of the two stable DM species 
through interactions entirely within 
the dark sector. Of particular relevance 
is the conversion process
\begin{align}
H_2H_2\leftrightarrow H_1H_1,
\label{eq:enhanced_conversion}
\end{align}
which receives a contribution from the 
quartic interaction governed by $\Lambda_1$.

For $m_{H_2}>m_{H_1}$, sufficiently efficient 
conversion can deplete the heavier DM 
population in favour of the lighter one. 
Unlike annihilation into SM particles, 
conversion processes do not directly 
reduce the total number of DM particles, 
but redistribute the dark-sector 
populations. Their impact on the final 
relic abundances is therefore determined 
by the interplay between conversion, 
annihilation and co-annihilation processes 
through the coupled Boltzmann equations.

To illustrate the potential suppression 
of the DD signal associated with the 
heavier DM component, it is useful to 
distinguish the fraction of the observed 
DM abundance accounted for by the 
entire inert sector,
\begin{align}
\xi_\mathrm{tot}
=
\frac{\Omega_{H_1}+\Omega_{H_2}}
{\Omega_{\rm tot}},
\end{align}
from the fraction of the inert-sector 
abundance carried by the heavier DM 
candidate,
\begin{align}
f_2
=
\frac{\Omega_{H_2}}
{\Omega_{H_1}+\Omega_{H_2}}.
\end{align}
The abundance weight entering the DD 
signal of $H_2$ is then given by
\begin{align}
\xi_2=f_2\, \xi_\mathrm{tot}.
\label{eq:DM_fraction_hierarchy}
\end{align}

Consequently, the contribution of the 
heavier component to the DD signal 
can be suppressed through two independent 
abundance factors: the underabundance 
of the entire inert sector relative 
to the observed DM abundance, and the 
small relative contribution of $H_2$ 
within the inert sector.

For example, if the two inert scalars 
account for $1\%$ of the observed DM 
abundance, and the heavier component 
constitutes only $1\%$ of the inert-sector 
abundance, its contribution to the DD 
signal is weighted by $\xi_2=10^{-4}$. 
According to the scaling relation in 
Eq.~(\ref{eq:DD_coupling_scaling}), this 
suppression could allow a Higgs-portal 
coupling up to two orders of magnitude 
larger than that of a single-component 
DM candidate saturating the observed 
abundance, provided that the remaining 
constraints are satisfied. 

This mechanism opens the possibility 
of an approximate separation between 
the phenomenological roles of the two 
inert doublets. The lighter DM candidate, 
$H_1$, can account for most of the 
surviving inert-sector abundance while 
retaining a small Higgs-portal coupling, 
$\Lambda_3$. Meanwhile, the suppressed 
abundance of $H_2$ can accommodate a 
larger Higgs-portal coupling, $\Lambda_2$, 
allowing the second inert doublet to 
contribute more significantly to the 
EWPT dynamics.

\subsubsection*{Extended scan of the dark-sector interactions}

In the previous scans, the dark-sector 
quartic couplings were fixed to values 
close to $0.1$, and the conversion 
coupling was restricted to the interval 
$\Lambda_1\in[-0.2,0.2]$. To investigate 
the impact of enhanced conversion, we 
now extend the range of $\Lambda_1$ 
and allow for larger values of the 
remaining dark-sector quartic couplings.

In particular, we perform an extended 
scan of scenario B with
\begin{align}
\lambda_{11}&=1.1 \,,
&
\lambda_{22}&=1.12 \,,
\nonumber\\
\lambda_{12}&=1.13 \,,
&
\lambda'_{12}&=1.14\,,
\label{eq:PT_large_dark_couplings}
\end{align}
with $\Lambda_1\in[-2,2]$.
The larger values of the inert 
self-couplings $\lambda_{11}$ and 
$\lambda_{22}$ enlarge the range of 
inter-doublet interactions compatible 
with the boundedness-from-below 
conditions, and also relax the 
global-minimum bounds on $\Lambda_2$ 
and $\Lambda_3$ in Eq.~(\ref{eq:Lam23stab}). 
The modified values of 
$\lambda_{12}$ and $\lambda'_{12}$ 
also affect the quartic interactions 
governing conversion between different 
inert scalar species.

It is important to emphasise that 
these modifications influence not only 
the relic abundances of the two DM 
candidates but also the thermal 
evolution of the scalar potential. 
As discussed in 
Section~\ref{sec:PT_one_loop}, the 
dark-sector quartic interactions enter 
the tree-level potential along 
inert-doublet background field 
directions, as well as the thermal 
mass corrections, matching relations 
and two-loop contributions to the 
effective potential.

The extended scan therefore probes 
the combined effects of enhanced 
conversion and modified dark-sector 
scalar interactions on the viability 
of strong transitions.

\begin{figure}[ht]
\centering
\includegraphics[width=1\textwidth]
{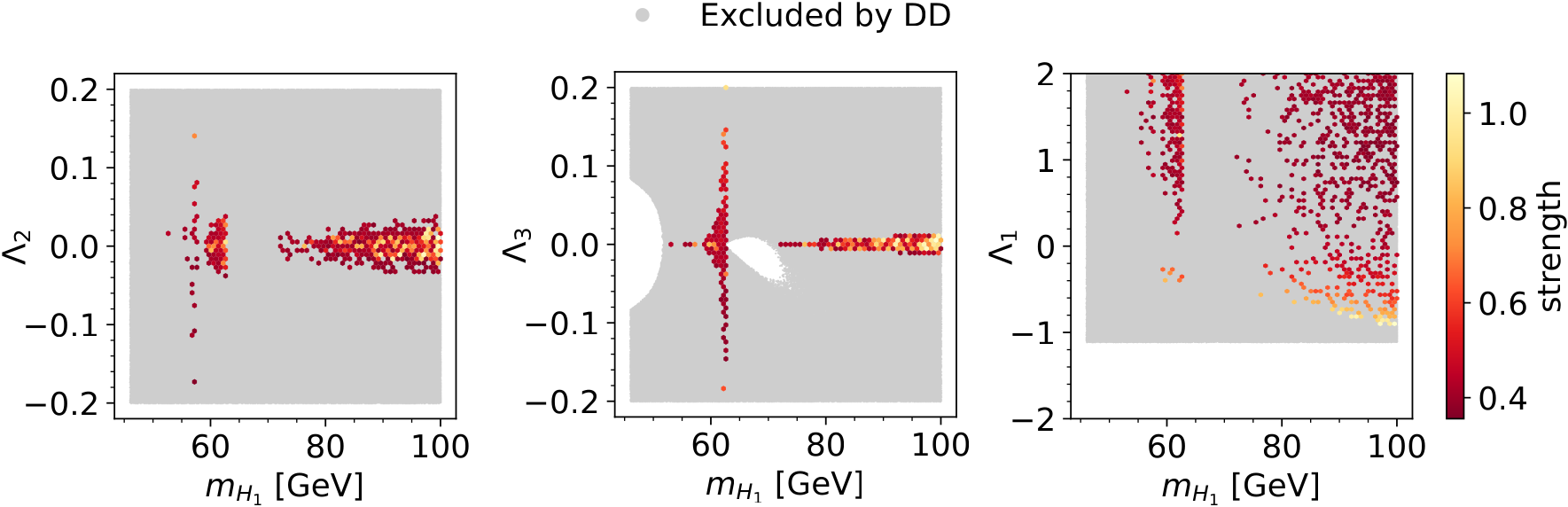}
\\[-2mm]
\caption{Extended scan of scenario B with an 
enlarged range of the conversion coupling 
$\Lambda_1$ and the dark-sector quartic 
couplings fixed according to 
Eq.~(\ref{eq:PT_large_dark_couplings}). 
Grey points are excluded by the DD 
constraints, while coloured hexagonal 
bins contain surviving parameter points. 
The colour indicates the maximum 
transition strength obtained within 
each bin. Unpopulated regions arise 
from DM overproduction and the 
theoretical constraints on the 
scalar potential. Unlike the initial 
scan of scenario B, the extended scan 
contains parameter points with $\mathcal{S}>1$ 
that satisfy the imposed DD constraints, 
subject to the perturbative limitations 
discussed in the text.}
\label{fig:scenario_B_large_couplings}
\end{figure}

The results of the extended scan are 
presented in 
Fig.~\ref{fig:scenario_B_large_couplings}. 
In contrast to the initial scan of 
scenario B and the dedicated scan of 
the Higgs-resonance region, the enlarged 
parameter space contains configurations 
with $\mathcal{S}>1$ that satisfy the imposed 
DD constraints. The strongest transitions 
displayed in the figure are associated 
with negative values of $\Lambda_1$.

These results illustrate the potential 
of the multi-component dark sector to 
alleviate the tension between DM DD 
constraints and the EWPT strength. 
A sizeable interaction with the active 
doublet need not imply an excessive 
DD signal if the corresponding stable 
scalar constitutes a sufficiently small 
fraction of the observed DM abundance.

The conversion interactions thus provide 
additional freedom, absent in the 
conventional I(1+1)HDM, to reconcile 
the relic-density requirements with 
the interactions favouring a strong 
EWPT. Nevertheless, the enlarged 
dark-sector quartic couplings required 
in this scan raise an important question 
regarding the perturbative consistency 
of the model at the scales relevant 
to the finite-temperature calculation.

\subsubsection*{Perturbative consistency and renormalisation group evolution}
\label{sec:PT_perturbative_consistency}

Although the extended scan presented above identifies 
parameter configurations supporting strong transitions 
while satisfying the imposed DD constraints, their 
viability requires a further assessment of the 
perturbative consistency of the model.

The theoretical constraints imposed at zero 
temperature, including perturbative unitarity, 
restrict the scalar quartic couplings at the 
input scale. However, satisfying these constraints 
does not necessarily guarantee that the couplings 
remain within a perturbatively controlled regime 
at the higher scales relevant to the dimensional 
reduction analysis.

In particular, the sizeable dark-sector quartic 
couplings employed in the extended scan exhibit 
rapid RG evolution. Their increasing magnitudes 
can compromise the perturbative expansion already 
at scales comparable to those entering the 
finite-temperature calculation.

\begin{figure}[ht!]
\centering
\includegraphics[width=0.47\linewidth]
{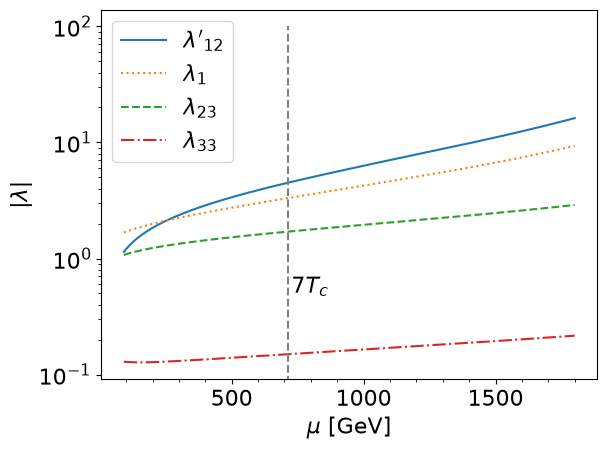}
~
\includegraphics[width=0.47\linewidth]
{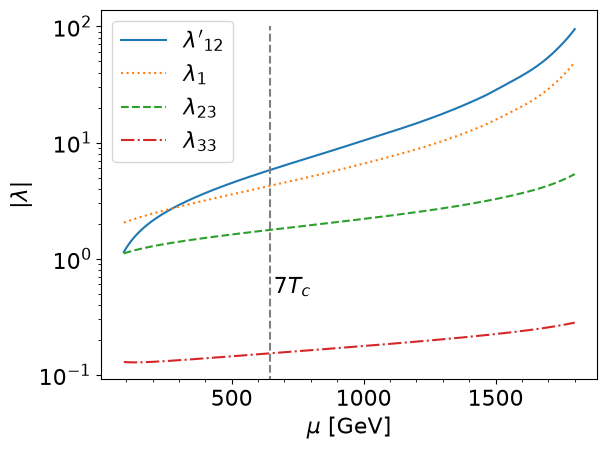}
\\[-3mm]
\caption{RG evolution of selected scalar quartic 
couplings for the benchmark points exhibiting the weakest 
(left) and the strongest (right) transitions among the 
points from the extended scan of scenario B 
presented in 
Fig.~\ref{fig:scenario_B_large_couplings}. 
The vertical dashed lines indicate the scale 
$7\,T_c$, approximately corresponding to the 
four-dimensional renormalisation scale employed 
in the dimensional reduction procedure. 
In both examples, some scalar quartic couplings 
exceed $\pi$ below this scale and subsequently 
exceed $4\,\pi$ below $2\,\mathrm{TeV}$.}
\label{fig:ScenarioB-LD-Poles}
\end{figure}

Fig.~\ref{fig:ScenarioB-LD-Poles} illustrates 
the RG evolution of selected scalar quartic 
couplings for two representative parameter 
points from the extended scan of scenario B, 
corresponding to the weakest and strongest 
transitions displayed in 
Fig.~\ref{fig:scenario_B_large_couplings}.

In both examples, some of the quartic couplings 
exceed $\pi$ at renormalisation scales below 
$7\,T_c$ and, continuing the running, exceed $4\,\pi$ 
below $2\,\mathrm{TeV}$. The former is particularly 
relevant to the present calculation, since the 
four-dimensional couplings entering the matching 
relations are evaluated at 
$\bar{\mu}=4\pi T e^{-\gamma_E}\simeq7.06\,T$ 
(Section~\ref{sec:PT_two_loop}).

Consequently, the rapid growth of the scalar 
quartic couplings is not merely a limitation 
on the validity of the model at scales far 
above the electroweak scale. Instead, it 
directly affects the regime in which the 
matching relations and the two-loop effective 
potential are evaluated.

Although the numerical thresholds $\pi$ and 
$4\pi$ do not constitute universal boundaries 
of perturbative validity, the observed RG 
behaviour indicates that higher-order 
corrections may become sizeable and that 
the perturbative expansion underlying the 
dimensional reduction procedure may no 
longer be sufficiently well controlled.

The rapid RG evolution observed in this 
extended scan should be contrasted with 
that of the benchmark configurations 
involving smaller dark-sector quartic 
couplings. In the latter case, the onset 
of large-coupling behaviour occurs at 
scales no lower than approximately 
$10^7\,\GeV$ in the examples investigated, 
well above the scales relevant to the 
present finite-temperature calculation.

The perturbative limitation associated 
with the large-coupling regime may also 
affect the reliability of the DM 
phenomenology. Although the relic-density 
and DD calculations are performed at 
substantially lower energy scales, 
higher-order corrections involving the 
sizeable dark-sector interactions could 
modify the predicted abundances and 
scattering rates. A dedicated investigation 
would be required to quantify the impact 
of such corrections on the phenomenological 
viability of the surviving parameter 
points.

We therefore regard the configurations 
supporting $\mathcal{S}>1$ in the extended scan as 
an indication of the potential of enhanced 
dark-sector interactions to alleviate 
the tension between the DD constraints 
and the EWPT strength, rather than as 
a conclusive identification of a 
perturbatively reliable region satisfying 
both requirements.

More generally, these results highlight 
a limitation of accommodating strong 
electroweak PTs through sizeable scalar DM
interactions: although increasing the 
dark-sector couplings can provide 
additional freedom in satisfying the 
phenomenological constraints, the 
associated RG evolution can substantially 
restrict the range of validity of the 
perturbative description.

\section{Conclusion and outlook}
\label{sec:conclusion}

We have investigated the electroweak phase transition (EWPT) in 
the $\Z_2\times\Z_2$-symmetric I(2+1)HDM, a three-Higgs-doublet 
model with two independently stable scalar dark matter (DM) 
candidates. The exact discrete symmetry, preserved by the 
present-day electroweak vacuum, ensures the stability of both 
DM candidates while allowing interactions between the two inert 
families. Our objective has been to establish whether the 
additional scalars responsible for the two-component nature of 
DM can also facilitate a strongly first-order EWPT while 
satisfying the theoretical and experimental constraints on the 
model.

The presence of a second inert doublet enriches both the vacuum 
structure and the zero-temperature phenomenology of the model. 
A particularly 
distinctive feature of the model is the possibility of conversion 
processes between the two inert families, which can substantially 
modify their relative relic abundances. Consequently, the relative 
contributions of the two DM candidates to the observed abundance 
need not reflect the strength of their interactions with the 
visible sector.

We have investigated the thermal evolution of the scalar potential 
using dimensional reduction, evaluating the effective potential 
of the resulting three-dimensional EFT at two-loop order and 
following the minima in the real neutral field space of all three 
doublets. Within the benchmark scenarios considered, the relative 
mass hierarchy between the two inert families emerges as a key 
factor in determining the transition strength. A large inter-family 
mass splitting suppresses the thermal contribution of the heavier 
family, and no strongly first-order transitions are found in 
scenario A. Conversely, a small mass splitting, as in scenario B, 
allows both inert doublets to contribute appreciably to the 
finite-temperature effective potential, yielding strongly first-order 
transitions in both one-step and two-step thermal histories. The 
strongest transitions are associated with intermediate phases in 
which both inert doublets acquire non-zero vevs, temporarily 
breaking the discrete symmetry before its restoration in the 
phenomenologically relevant electroweak vacuum.


A central result of our analysis is the considerable tension 
between accommodating a strongly first-order EWPT and satisfying 
DM direct-detection constraints. Within the benchmark regions 
investigated, the sizeable Higgs-portal couplings that favour 
strong transitions also enhance the spin-independent DM--nucleon 
scattering cross sections. Even allowing the two inert scalars 
to account for only a fraction of the observed DM abundance, 
the abundance-rescaled LZ constraints exclude all strongly 
first-order transitions, as shown in scenario B as an example. 
The surviving parameter points yield transition strengths of 
$\mathcal{S}\simeq0.33$--$0.37$, a regime in which the nature 
of the transition cannot be reliably established within 
perturbation theory.

We have explored two mechanisms for alleviating this tension. 
Resonantly enhanced annihilation near $m_{H_1}\simeq m_h/2$ 
suppresses the relic abundance of $H_1$, allowing for larger 
values of $\Lambda_3$. Although this mechanism increases the 
transition strength to $\mathcal{S}\simeq0.7$, it is insufficient 
to yield strongly first-order transitions within the parameter 
region investigated. A second mechanism, characteristic of 
the multi-component nature of the dark sector, relies on 
enhanced conversion between the two DM candidates. Efficient 
conversion can deplete the heavier DM component, allowing it 
to retain a sizeable Higgs-portal coupling, while the lighter 
component accounts for most of the surviving inert-sector 
abundance with a comparatively small portal coupling. By 
extending the range of the conversion coupling $\Lambda_1$ 
and increasing the dark-sector quartic couplings, we identify 
parameter regions in which the perturbative calculation predicts 
transitions with $\mathcal{S}>1$ that satisfy the direct-detection 
constraints.

However, the sizeable dark-sector quartic couplings required 
in these regions exhibit rapid renormalisation group evolution. 
Some couplings exceed $\pi$ below the renormalisation scale 
$\bar{\mu}\simeq 7 \,T_c$ employed in the dimensional reduction 
procedure and subsequently exceed $4\pi$ below $2\,\mathrm{TeV}$. 
This behaviour contrasts with that observed in our initial 
scans with smaller dark-sector quartic couplings, where the 
onset of large-coupling behaviour occurs at scales above 
approximately $10^7\,\GeV$. The rapid growth of the quartic 
couplings therefore compromises the reliability of the 
perturbative description at scales directly relevant to the 
finite-temperature calculation. We consequently interpret 
these results as an indication of the potential of enhanced 
DM conversion to alleviate the tension between direct detection 
and a strongly first-order EWPT, rather than as a conclusive 
identification of a perturbatively reliable parameter region 
satisfying both requirements.

More generally, our findings illustrate that the cosmological 
role of an extended dark sector cannot necessarily be inferred 
from its present-day DM phenomenology alone. A particle species 
constituting a negligible fraction of the observed DM abundance 
may nevertheless have played a significant role in shaping the 
thermal history of the Universe. Conversely, the interactions 
governing the relative abundances of different DM species can 
indirectly determine the viability of the Higgs-portal interactions 
responsible for strengthening the EWPT.

Several directions remain open for future investigations. The inclusion of higher-dimensional operators in the 
dimensionally reduced EFT would allow for a more systematic 
assessment of its validity in regions supporting particularly 
strong transitions, while non-perturbative lattice studies 
could establish the nature of the transition in regions where 
the perturbative expansion becomes unreliable.

Furthermore, the present analysis characterises the transition 
at the critical temperature. A dedicated investigation of 
bubble nucleation, the completion of multi-step transitions 
and the resulting stochastic gravitational-wave (GW) background 
would establish whether GW observations could provide a 
complementary probe of multi-component DM sectors, alongside 
collider and DM direct- and indirect-detection experiments. 
Finally, extensions of this framework with symmetry assignments 
capable of accommodating dark CP violation could provide an 
avenue for investigating the connection between DM and the 
origin of the baryon asymmetry of the Universe.



\vspace{5mm}
\subsection*{Acknowledgement}
The authors acknowledge financial support from the Research Ireland Awards Grant 21/PATH-S/9475 (MOREHIGGS) under the SFI-IRC Pathway Program. 

\appendix
\section{Dependence of the EWPT on the dark-sector quartic couplings}
\label{sec:DarkCouplings}

In the initial numerical scans presented in Section~\ref{sec:PT}, 
we fixed the dark-sector quartic couplings to relatively small 
values,
\begin{align}
\lambda_{11}=0.10,\quad
\lambda_{22}=0.11,\quad
\lambda_{12}=0.12,\quad
\lambda'_{12}=0.13.
\label{eq:fixed_dark_couplings}
\end{align}
This choice was motivated by our objective of isolating the 
dependence of the EWPT dynamics on the inert scalar mass spectrum 
and the phenomenologically relevant couplings $\Lambda_1$, 
$\Lambda_2$ and $\Lambda_3$. In this appendix, we investigate 
the sensitivity of the thermal history and the transition strength 
to variations of these fixed dark-sector quartic couplings.

For this purpose, we select the parameter points of scenario B 
that yield transition strengths of $\mathcal{S}>0.6$ and repeat the 
finite-temperature analysis, varying each of the four dark-sector 
quartic couplings independently according to
\begin{align}
\lambda_{ij}\longrightarrow k\,\lambda_{ij},
\qquad k=0.5,\;1.5,
\label{eq:dark_coupling_variation}
\end{align}
with an analogous rescaling of $\lambda'_{12}$, while keeping 
the remaining physical input parameters unchanged. We denote 
the transition strengths before and after the modification 
of the corresponding coupling by $\mathcal{S}$ and $\mathcal{S}'$, respectively.

Since decreasing and increasing the individual couplings 
generally lead to opposite qualitative trends, we present 
only the results corresponding to a $50\%$ increase in 
each coupling.

The impact of these variations is not restricted to the 
strength of the transition. In particular, modifying the 
dark-sector quartic interactions can alter the relative 
depths of the competing minima and thereby change the 
sequence of symmetry breaking. To distinguish these 
effects, we classify the resulting thermal histories 
into four categories:
\begin{enumerate}
\item One-step thermal histories that remain one-step 
after the modification of the coupling;

\item Two-step thermal histories that remain two-step 
after the modification of the coupling;

\item One-step thermal histories that become two-step 
after the modification of the coupling;

\item Two-step thermal histories that become one-step 
after the modification of the coupling.
\end{enumerate}

\begin{figure}[h!]
\centering
\includegraphics[width=0.47\linewidth]{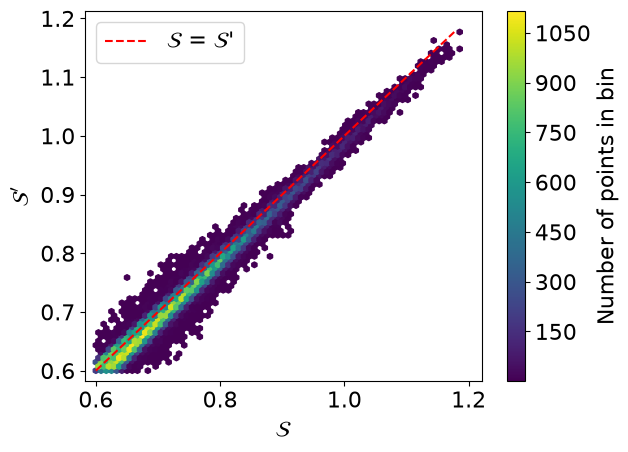}
~ 
\includegraphics[width=0.47\linewidth]{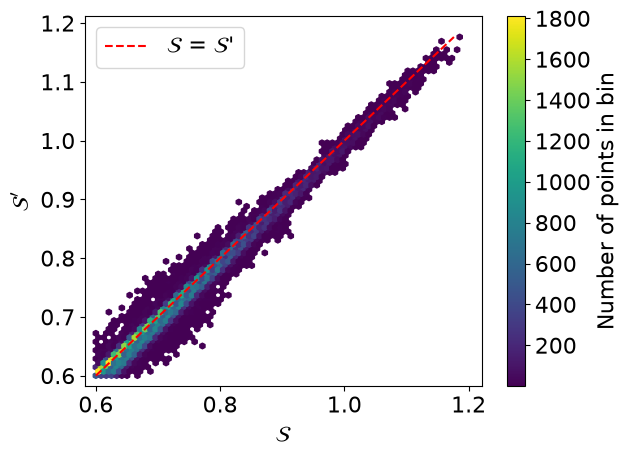}
\\[1mm]
\includegraphics[width=0.47\linewidth]{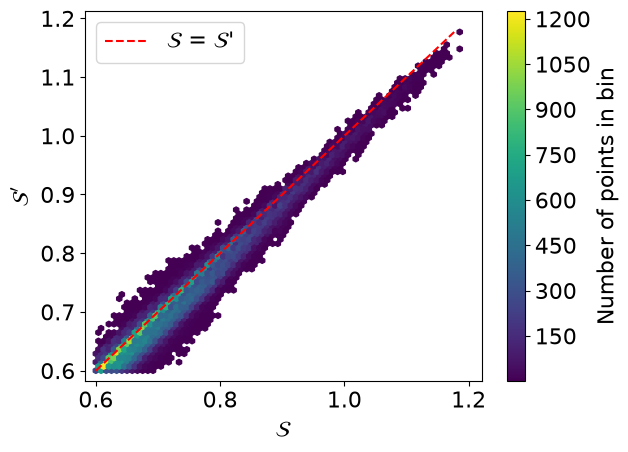}~
\includegraphics[width=0.47\linewidth]{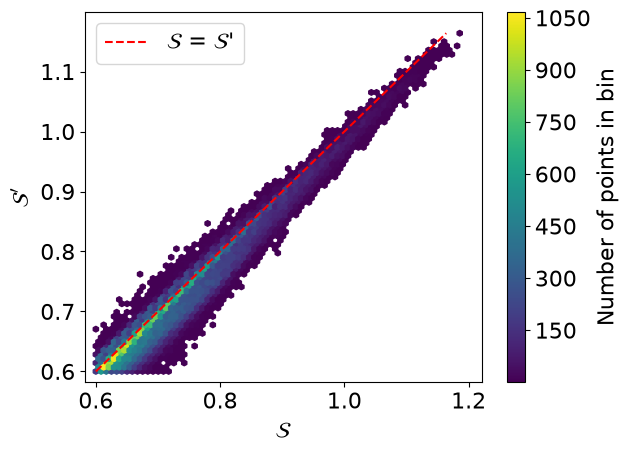}
\\[-4mm]
\caption{Heat map of the strength of the phase transition with increased $\lambda_{12}$ (top left), $\lambda'_{12}$ (top right), $\lambda_{11}$ (bottom left) and $\lambda_{22}$ (bottom right).
Comparison of the transition strengths before ($\mathcal{S}$) 
and after ($\mathcal{S}'$) increasing each of the indicated dark-sector 
quartic couplings by $50\%$, for parameter points retaining 
their one-step thermal histories. The dashed diagonal 
corresponds to $\mathcal{S}'=\mathcal{S}$. The colour of each hexagonal bin 
indicates the number of parameter points contained within 
that bin.}
\label{fig:DarkCouplings_case1}
\end{figure}

\begin{figure}[h!]
\centering
\includegraphics[width=0.47\linewidth]{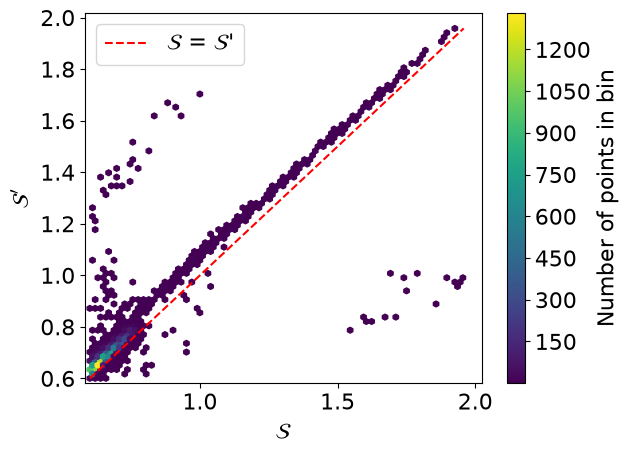}~
\includegraphics[width=0.47\linewidth]{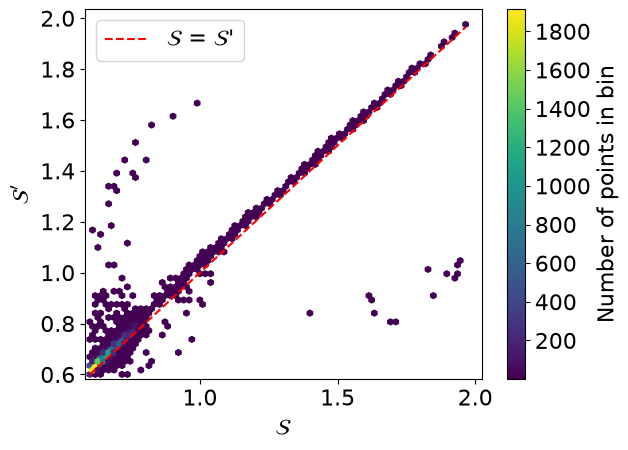}\\[1mm]
\includegraphics[width=0.47\linewidth]{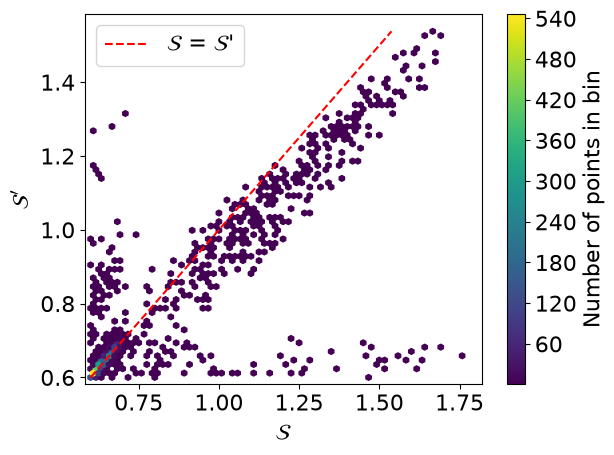}~
\includegraphics[width=0.47\linewidth]{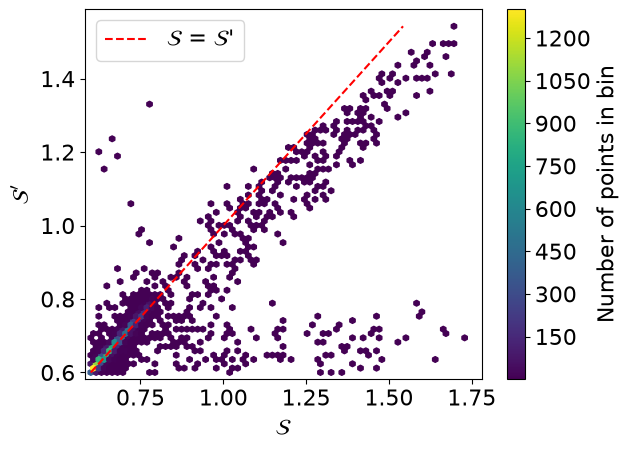}\\[-4mm]
\caption{Heat map of the strength of the phase transition with increased $\lambda_{12}$ (top left), $\lambda'_{12}$ (top right), $\lambda_{11}$ (bottom left) and $\lambda_{22}$ (bottom right). Comparison of the transition strengths before ($\mathcal{S}$) 
and after ($\mathcal{S}'$) increasing each of the indicated dark-sector 
quartic couplings by $50\%$, for parameter points retaining 
their two-step thermal histories. For each thermal history, 
the strength of the strongest transition is displayed. 
The remaining conventions follow those of 
Fig.~\ref{fig:DarkCouplings_case1}.}
\label{fig:DarkCouplings_case2}
\end{figure}

\begin{figure}[h!]
\centering
\includegraphics[width=0.47\linewidth]{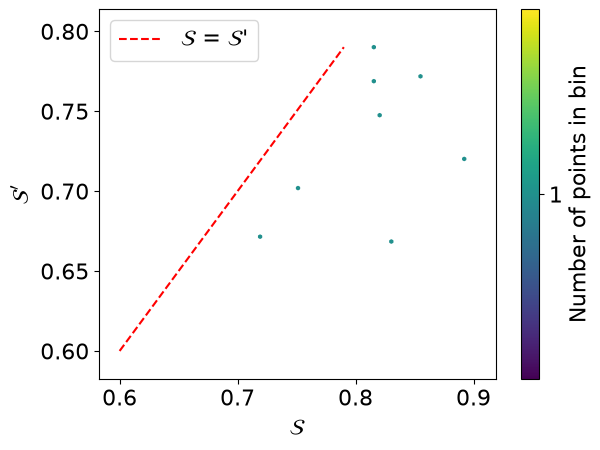}\\[1mm]
\includegraphics[width=0.47\linewidth]{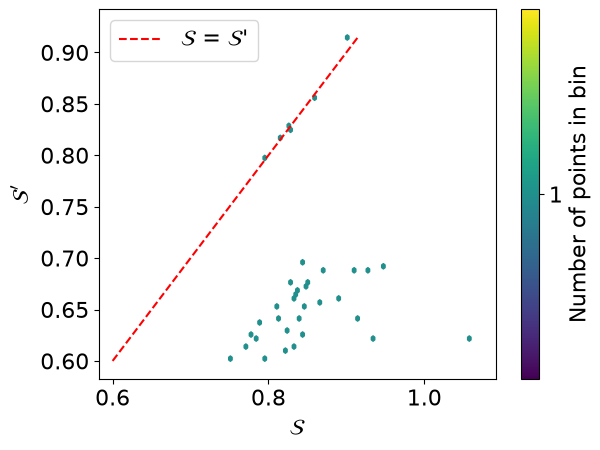}~
\includegraphics[width=0.47\linewidth]{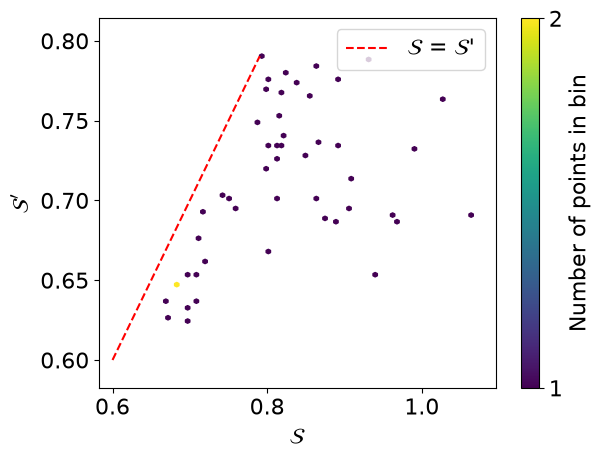}\\[-4mm]
\caption{Heat map of the strength of the phase transition with increased $\lambda'_{12}$ (top), $\lambda_{11}$ (bottom left) and $\lambda_{22}$ (bottom right). Comparison of the transition strengths before ($\mathcal{S}$) 
and after ($\mathcal{S}'$) increasing each of the indicated dark-sector 
quartic couplings by $50\%$, for parameter points whose 
thermal histories change from one-step to two-step. 
The appearance of an intermediate phase reflects the 
sensitivity of the competing minima to the dark-sector 
quartic interactions. The remaining conventions follow 
those of Fig.~\ref{fig:DarkCouplings_case1}.}
\label{fig:DarkCouplings_case3}
\end{figure}

\begin{figure}[h!]
\centering
\includegraphics[width=0.47\linewidth]{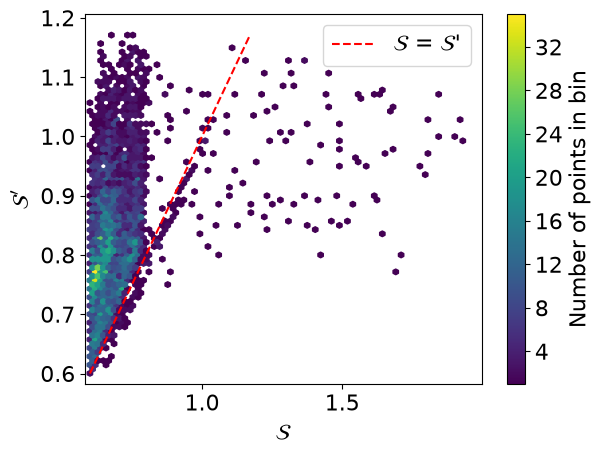}~
\includegraphics[width=0.47\linewidth]{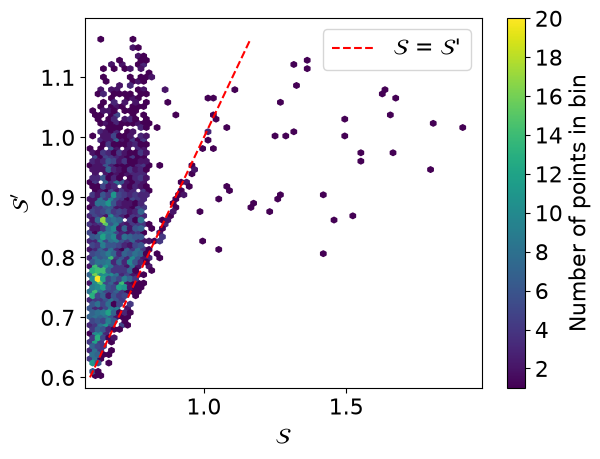}\\[1mm]
\includegraphics[width=0.47\linewidth]{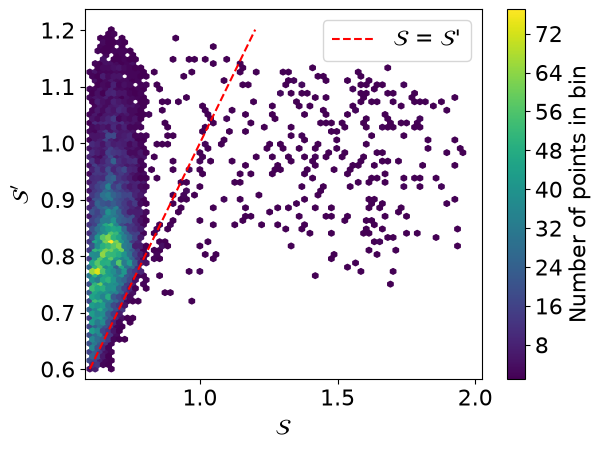}~
\includegraphics[width=0.47\linewidth]{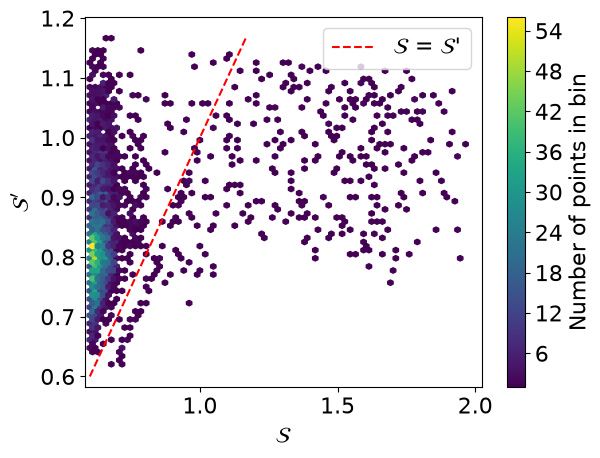}\\[-4mm]
\caption{Heat map of the strength of the phase transition with increased $\lambda_{12}$ (top left), $\lambda'_{12}$ (top right), $\lambda_{11}$ (bottom left) and $\lambda_{22}$ (bottom right). Comparison of the transition strengths before ($\mathcal{S}$) 
and after ($\mathcal{S}'$) increasing each of the indicated dark-sector 
quartic couplings by $50\%$, for parameter points whose 
thermal histories change from two-step to one-step. 
The disappearance of the intermediate phase can lead to 
a substantial modification of the maximum transition 
strength. The remaining conventions follow those of 
Fig.~\ref{fig:DarkCouplings_case1}.}
\label{fig:DarkCouplings_case4}
\end{figure}

For thermal histories involving more than one transition, 
we consider the strength of the strongest transition, 
following the convention adopted in Section~\ref{sec:PT}.

\subsection{One-step thermal histories}

The first category constitutes the largest fraction of 
the parameter points considered in this analysis, reflecting 
the greater prevalence of one-step thermal histories in 
the original scan of scenario B.

Along the active-doublet direction, $v_1=v_2=0$, the 
dark-sector quartic couplings do not enter the tree-level 
potential or the tree-level field-dependent masses of 
the scalar particles. Consequently, their influence on 
one-step transitions arises through radiative and thermal 
corrections.

In particular, these couplings contribute to the thermal 
mass corrections of the inert scalars, thereby modifying 
their resummed contributions to the effective potential. 
They also enter the renormalisation group equations, 
the dimensional reduction matching relations and the 
two-loop corrections to the scalar effective potential. 
Although these effects can modify the potential barrier 
along the active-doublet direction, their individual 
contributions are not isolated in the present analysis.

The comparison between $\mathcal{S}$ and $\mathcal{S}'$ for this category 
is presented in Fig.~\ref{fig:DarkCouplings_case1}. 
The distribution of parameter points is concentrated 
around the diagonal $\mathcal{S}'=\mathcal{S}$, indicating that the 
transition strength is generally insensitive to moderate 
variations of the dark-sector quartic couplings.

To quantify this effect, we define the relative change 
in the transition strength as
\begin{align}
\delta \mathcal{S}
=
\frac{\mathcal{S}'-\mathcal{S}}{\mathcal{S}}\times 100\%.
\label{eq:relative_PT_strength}
\end{align}
For the one-step thermal histories considered here, 
we obtain an average relative change of approximately 
$-1\%$, although individual parameter points can exhibit 
deviations of up to approximately $\pm 20\%$.

These results indicate that, within the small-coupling 
regime investigated in the initial scan, fixing the 
dark-sector quartic couplings provides a reasonable 
approximation for the study of one-step transitions. 
The transition strength in this region is predominantly 
controlled by the scalar mass spectrum and the interactions 
between the active and inert doublets.

\subsection{Two-step thermal histories}

The situation is qualitatively different for thermal 
histories involving intermediate phases with non-zero 
inert-doublet background fields. In addition to the 
radiative and thermal effects discussed above, the 
dark-sector quartic couplings enter the tree-level 
potential explicitly along the inert-doublet directions.

For real and electrically neutral background fields, 
the quartic part of the tree-level potential restricted 
to the inert directions, $v_3=0$, takes the form
\begin{align}
V_{\mathrm{dark}}^{(4)}(v_1,v_2)
&=
\frac{\lambda_{11}}{4}v_1^4
+\frac{\lambda_{22}}{4}v_2^4
\nonumber\\
&\quad+
\frac{\lambda_{12}+\lambda'_{12}+2\lambda_1}{4}
v_1^2v_2^2
\nonumber\\
&=
\frac{\lambda_{11}}{4}v_1^4
+\frac{\lambda_{22}}{4}v_2^4
+\frac{\Lambda_1}{2}v_1^2v_2^2.
\label{eq:dark_background_potential}
\end{align}

The inert self-couplings $\lambda_{11}$ and $\lambda_{22}$ 
therefore directly affect the depth and location of 
minima involving non-zero inert-doublet background 
fields. Their variation can modify the temperature 
at which these minima become energetically favourable, 
the critical temperatures of the subsequent transitions 
and the discontinuities in the scalar background fields.

It is worth noting that, in our chosen physical parameter 
basis, $\Lambda_1$ is held fixed when varying $\lambda_{12}$ 
or $\lambda'_{12}$. Consequently, the coefficient of 
$v_1^2v_2^2$ in Eq.~(\ref{eq:dark_background_potential}) 
remains unchanged under these variations, since the 
corresponding change is compensated by $\lambda_1$. 
The effects of $\lambda_{12}$ and $\lambda'_{12}$ on 
the thermal histories considered here therefore arise 
through their contributions to the scalar fluctuations, 
thermal corrections, matching relations and higher-order 
terms in the effective potential.

The results for parameter points retaining their two-step 
thermal histories are presented in 
Fig.~\ref{fig:DarkCouplings_case2}. Compared with the 
one-step configurations, these parameter points exhibit 
a more pronounced sensitivity to variations of the 
dark-sector quartic couplings, particularly to those 
of the inert self-couplings $\lambda_{11}$ and 
$\lambda_{22}$.

This behaviour reflects the additional dependence of 
the transition dynamics on the structure of the scalar 
potential away from the active-doublet direction. 
Consequently, an understanding of multi-step thermal 
histories requires consideration of the interactions 
entirely within the dark sector, even when these 
interactions do not directly enter the leading-order 
DM scattering amplitudes.

\subsection{Modifications of the thermal history}

Of particular interest are parameter configurations 
for which variations of the dark-sector quartic 
couplings change the number of steps in the thermal 
history. These configurations correspond to the 
third and fourth categories introduced above and 
are presented in Figs.~\ref{fig:DarkCouplings_case3} 
and~\ref{fig:DarkCouplings_case4}, respectively.

The appearance or disappearance of an intermediate 
phase illustrates the sensitivity of the thermal 
history to the relative depths of the competing 
minima. A comparatively modest variation of a 
dark-sector quartic coupling can change the ordering 
of these minima as the temperature decreases, 
thereby modifying the sequence through which the 
phenomenologically relevant electroweak vacuum 
is established.

The most pronounced changes in the transition 
strength are observed for parameter points in 
the fourth category, where an initially two-step 
thermal history becomes a one-step thermal history. 
For these configurations, the relative change in 
the transition strength is typically of order 
$20\%$, with individual parameter points exhibiting 
changes of up to approximately $80\%$.

The disappearance of the intermediate phase is 
particularly relevant for configurations in which 
the strongest transition in the original thermal 
history involves non-zero background fields along 
the inert-doublet directions. In such cases, the 
modification of the dark-sector interactions can 
eliminate the thermal history responsible for the 
enhanced transition strength.

We emphasise that, when the number of steps changes, 
the comparison between $\mathcal{S}$ and $\mathcal{S}'$ does not 
necessarily correspond to a comparison between 
the same pair of phases. Instead, it quantifies 
the change in the maximum transition strength 
associated with the entire thermal history.

\subsection{Implications for the numerical analysis}

The results presented in this Appendix demonstrate 
that the impact of the dark-sector quartic couplings 
depends substantially on the nature of the thermal 
history. Within the small-coupling regime considered 
here, moderate variations of these interactions 
generally have a limited impact on the strength of 
one-step transitions. By contrast, their influence 
can become significant in thermal histories involving 
intermediate phases with non-zero inert-doublet 
background fields.

In particular, the dark-sector quartic interactions 
can determine not only the strength of the transition 
but also whether a given intermediate phase is 
realised during the thermal evolution of the scalar 
potential.

These observations motivate the choice of fixing 
the dark-sector quartic couplings in the initial 
scans presented in Section~\ref{sec:PT}, while 
also highlighting the limitations of this 
approximation for multi-step thermal histories. 
A comprehensive determination of the regions 
supporting strong multi-step transitions would 
require a systematic exploration of these 
additional directions in the parameter space.

Furthermore, the relatively mild dependence 
observed for one-step transitions should not 
be extrapolated to the large-coupling regime 
investigated in Section~\ref{sec:DD_conversion}. 
In that regime, the enhanced dark-sector 
interactions can substantially modify the 
relic abundances, thermal corrections and 
renormalisation group evolution of the model.

The dark-sector quartic couplings thus provide 
additional freedom in determining the cosmological 
properties of the I(2+1)HDM, beyond their role 
in governing the present-day two-component DM 
phenomenology.

\bibliographystyle{JHEP} 
\bibliography{DEWBGZ2XZ2.bib}

\end{document}